\documentclass[twocolumn,astrosymb,times]{aastex701}
\usepackage{xcolor}
\usepackage{rotating}
\usepackage{booktabs}
\usepackage{textcomp, gensymb}
\usepackage{tabularx}
\usepackage{amsmath}

\shortauthors{P\'erez Paolino et al.}

\newcommand{\tdesc}[1]{\parbox[t]{0.5\textwidth}{\strut #1\strut}}
\begin{document}

\title{The Magnetic Evolution of Pre-Main-Sequence Stars from 1 Myr to the Main Sequence: Empirical Trends in Field Strength, Structure, and Rotation}
\correspondingauthor{Facundo P\'erez Paolino}
\author[0000-0002-4128-7867, gname=Facundo, sname=P\'erez Paolino]{Facundo P\'erez Paolino}
\affiliation{Department of Astronomy, California Institute of Technology, 1216 East California Blvd, Pasadena, CA 91125, USA}
\email[show]{fperezpa@caltech.edu}
\author{Lynne A. Hillenbrand}
\affiliation{Department of Astronomy, California Institute of Technology, 1216 East California Blvd, Pasadena, CA 91125, USA}
\email{lah@astro.caltech.edu}

\author[0000-0001-8642-5867]{Jeffrey S. Bary}
\email{jbary@colgate.edu}
\affiliation{Colgate University, 13 Oak Drive, Hamilton, NY 13346, USA}

\author[0000-0002-8634-1003]{Matthew K. Browning}
\email{m.k.m.browning@exeter.ac.uk}
\affiliation{Physics and Astronomy Department, University of Exeter, Stocker Rd, Exeter EX4 4QL, UK}

\author[0000-0002-8378-1062]{Erica Sawczynec}
\email{ericasaw@utexas.edu}
\affiliation{Department of Astronomy, The University of Texas at Austin, 2515 Speedway, Stop C1400, Austin, TX 78712, USA}

\begin{abstract}
We present the largest homogeneous sample of surface magnetic field measurements to date, derived from high-resolution IGRINS $H$- and $K$-band spectra and magnetized radiative-transfer models. Our sample contains 933 stars, 499 of them young stars and 409 main-sequence field dwarfs, spanning $0.1$--$1.3~M_\odot$ and evolutionary stages from $\sim$1~Myr to the zero-age main sequence. By combining the measured magnetic fields with stellar masses, ages, rotation periods, and convective turnover times, we trace the emergence of the magnetism--rotation relation across the pre-main sequence. At fixed mass, field strengths rise during the pre-main sequence, from characteristic values of $\sim1$~kG to $\sim2$--$4$~kG at a mass-dependent age. Stars at or near the main sequence have weaker fields, particularly the slow rotators, as expected once the unsaturated Rossby regime develops. This decline represents an evolutionary contrast between pre-main-sequence and main-sequence stars. Among stars younger than $\sim10$~Myr, $\langle B\rangle$ shows no statistically significant dependence on Rossby number or stellar mass. After 10~Myr, higher-mass stars move to larger Rossby numbers and reach the unsaturated regime first. The saturated and unsaturated magnetism--Rossby branches emerge gradually between $\sim10$ and 30~Myr and are well established among stars at or near the ZAMS. Young stars older than 30~Myr and main-sequence field dwarfs follow the $\langle B\rangle$--$Ro$ relation of main-sequence M dwarfs measured with CARMENES. We also test the energy-flux dynamo scaling of Christensen et al.\ (2009) and find that it reproduces the rise of the field of the saturated stars. These results suggest an evolutionary history in which the characteristic strength of the magnetic field is set mainly by the stellar structure and convective power, while rotation only becomes the dominant regulator after substantial contraction and internal structural evolution. 
\end{abstract}

\keywords{Early stellar evolution (434) --- Star formation (1569) --- Stellar Magnetic fields (1610) --- High-Resolution Spectroscopy (2096) --- Pre-Main-Sequence Stars (1290)}

\section{Introduction}
Stars lead magnetic lives. From birth through the end of their adolescence, they contract, spin up, develop their dynamos, and generate magnetic fields that evolve alongside their internal structure and rotation \citep{Basri2021}. In cool stars, stellar activity is largely an observable manifestation of the underlying magnetic field \citep[e.g.,][]{Vaiana81_x-ray_emission,Berdyugina2005,Gudel04_x-rays_stars}. Magnetic fields produce a wide range of activity signatures throughout the stellar atmosphere, including cool photospheric spots, chromospheric plages and enhanced Ca~{\sc ii} H\&K and H$\alpha$ emission, hot X-ray- and UV-emitting coronae, and energetic flares \citep{Berdyugina2005,Gudel04_x-rays_stars}. Many of these diagnostics are empirically linked to the surface magnetic field: for example, chromospheric Ca~{\sc ii} H\&K emission increases with photospheric magnetic flux density \citep{Schrijver89_relations_between}, while coronal X-ray luminosity correlates approximately with the total unsigned magnetic flux over many orders of magnitude \citep{Pevtsov03_relationship_between}.

A star’s magnetic activity has been found to be correlated with rotation, often parameterized by the dimensionless Rossby number ($Ro$) which quantifies the balance between rotation and convection: $Ro = P_\star/\tau_c$, where $P_\star$ is the stellar rotation period and $\tau_c$ is the convective turnover time. Magnetic activity increases as $Ro$ decreases, reaching a threshold value $Ro_{\mathrm{sat}}$ below which activity becomes saturated, showing little or no further dependence on rotation rate \citep[e.g.,][]{wright_stellar-activity-rotation_2011, kochukhov2021, See2025}. These strong empirical correlations provide compelling evidence that stellar magnetic fields are generated by dynamo processes arising from the interaction between rotation and convective motions within the stellar interior \citep{Brun2017}.

When and how these rotation--activity relations emerge during the pre-main sequence is still unclear. \cite{stuart_modelling_2025} used observational data of $\sim600$ stars from four pre-main-sequence (PMS) clusters to model the emergence of the $L_X$--$Ro$ relation during the first 100~Myr, finding that higher-mass stars begin to form the unsaturated regime by 10~Myr, whereas the lowest-mass stars may take $\sim100$~Myr. For fully convective stars, the convective turnover time becomes extremely large ($\geq$500 days), leading to saturation of the magnetic field regardless of rotation period during the first Gyr of their evolution \citep{Johnstone2021}. It also remains uncertain if the development of a radiative core results in a change in the magnetism of the star.

Measurements of the total surface field rely mostly on high-resolution $H$- and $K$-band spectroscopy, where the broadening of magnetically sensitive lines is modeled using polarized radiative transfer codes \citep{Johns-Krull1999,valenti2001,johnskrull_magnetic_2007, kochukhov2021}. These techniques have revealed kilogauss magnetic fields in fully convective M dwarfs, reaching strengths as high as 8~kG \citep[e.g.,][]{Shulyak2019}, while Young Stellar Objects (YSOs) typically host fields between 1–3~kG \citep{lopez-valdivia_igrins_2023} yet show no evidence for a rotation–activity relation \citep{Getman2023}.

A complementary technique, Zeeman--Doppler imaging (ZDI), reconstructs the large-scale surface magnetic topology from time series of circularly polarized spectra \citep{Donati2009}. ZDI has mapped the large-scale fields of several dozen PMS stars, both accreting and weak-lined T~Tauri stars, in the MaPP and MaTYSSE programs and more recently with SPIRou, revealing a wide range of field strengths and topologies, their dependence on internal structure, and their variability on timescales of months to years \citep[e.g.,][]{Donati2014,donati_magnetic_2015,Yu2019,hill_magnetic_2019,nicholson_surface_2021,Zaire2024,Donati2026}. Among young solar-type stars, ZDI samples begin at $\sim$20~Myr \citep{Folsom2016,Rosen2016} and extend to Gyr ages \citep{Bellotti25_evolving_magnetic}, and the $\sim$50~Myr old stars LQ~Hya and V889~Her were among the first ZDI targets and have been mapped repeatedly over two decades \citep[e.g.,][]{Donati1999,Marsden2006,Jeffers2008,Lehtinen2022}. Because opposite polarities cancel in circular polarization, ZDI recovers only a small fraction of the total unsigned flux \citep{See2020,Kochukhov2020}, whereas Zeeman broadening of unpolarized lines measures the total field but not its topology. The two techniques are therefore complementary. 

Despite these advances, few studies have followed the total surface field of young stars across the pre-main sequence with a uniform spectroscopic approach. Existing measurements remain limited to relatively small samples of young stars \citep[e.g.,][]{lopez2021,Flores2022,flores_ishell_2024}. \citet{Flores2026} recently extended $K$-band iSHELL measurements of the mean surface field to 109 young stars, from Class~I/flat-spectrum sources younger than 1\,Myr to members of the Pleiades and AB~Doradus at $\sim$130\,Myr. They found that kilogauss fields persist after radiative cores form and that the weakest fields occur in stars with the thinnest convective envelopes ($M_{\rm conv}/M_\star<0.1$). APOGEE spectra have recently been used to measure fields homogeneously in M dwarfs of the Pleiades and Hyades, showing that field strengths decline between $\sim$120 and $\sim$650~Myr \citep{Wanderley2024a,Wanderley2026}, but these samples begin near the zero-age main sequence (ZAMS).

In this work, we make use of the Raw and Reduced IGRINS Spectral Archive to assemble the largest homogeneous sample of stellar magnetic field measurements to date. The stellar sources span ages from $\lesssim$1~Myr to the ZAMS for masses between 0.1 and 1.3~M$_{\odot}$. The sample also contains main-sequence field dwarfs observed by other IGRINS programs, which we retain as a main-sequence reference. 

The paper is structured as follows. Section~\ref{sec:sample} describes the sample selection and the high-resolution archival spectra used in our analysis. In Section~\ref{sec:models}, we detail the modeling and fitting procedure applied to the 933 stars in our sample. Section~\ref{sec:hr} presents the derivation of stellar masses and ages, which we combine with rotational periods to examine how magnetic field strength evolves as a function of stellar structure and rotation. In Section~\ref{sec:discussion}, we discuss the broader implications of our findings, and in Section~\ref{sec:conclusion}, we summarize our conclusions and outline directions for future work.

\section{Sample Selection}\label{sec:sample}
We use high-resolution near-infrared spectra from the Immersion GRating INfrared Spectrometer (IGRINS; \citealt{Park2014}) obtained through the Raw and Reduced IGRINS Spectral Archive (RRISA; \citealt{RRISA}). RRISA provides uniformly reduced \citep[IGRINS PLP;][]{Kaplan2024} and telluric-corrected spectra spanning over 18,000 observations of nearly 4,000 stars, collected at the 2.7-m Harlan J. Smith Telescope at McDonald Observatory \citep{Igrins_macdonald}, the 4.3-m Lowell Discovery Telescope, and the 8.1-m Gemini South telescope \citep{IGRINS_Gemini}. IGRINS delivers simultaneous $H$- and $K$-band (1.45–2.5~µm) spectra at a resolving power of $R \approx 45{,}000$, making it well suited for studies of stellar magnetism \citep[e.g.,][]{han_magnetic_2023}. Because IGRINS uses a fixed optical design, the resulting spectra are uniform in resolution and wavelength calibration, with negligible site-dependent RV or line-spread function differences, with one exception. Between April 2018 and May 2019 the instrument was out of focus, which reduced the effective resolving power to $R\approx30{,}000$. Of the 933 spectra of the analyzed sample, 209 (22\%; 103 from the Lowell Discovery Telescope and 106 from Gemini South) were taken in this period. The magnetic field is not significantly affected, however. In \citet{Myself_rotation}, refitting defocus-period IGRINS spectra of T~Tauri stars with models convolved to $R=30{,}000$ changed $\langle B\rangle$ by only 0.05--0.10~kG, well within the formal uncertainties. Consistent with this, at fixed $T_{\rm eff}$ and youth class the field strengths of the 209 defocus-period spectra are lower than those of the rest of the sample by a median of only 0.05~dex, less than the typical uncertainty of $\langle B\rangle$.

We selected RRISA science targets whose best $K$-band spectrum has S/N~$\geq75$ per resolution element, excluding telluric standards and calibrators. For stars with several IGRINS epochs, we use the epoch with the highest $K$-band S/N. In total, 1,174 stars pass these criteria. After removing 37 giants, 64 stars with high-confidence evidence of spectroscopic binarity (described below) and one star without a usable spectrum, the sample contains 1,072 stars, of which 1,070 could be fitted. We exclude 137 fits from the analysis: fits rejected on visual inspection (133; mostly poor data, the rest probable binaries or poorly fitting models), fits whose $\log g$ (posterior median) lies at the lower edge of the grid ($\log g\leq3.05$; 20), and the fits of five FU~Ori-type objects, whose spectra are not photospheric. Some fits fail more than one of these tests. The analyzed sample contains the remaining 933 stars: 499 young stars, 409 main-sequence field dwarfs and 25 stars whose status is ambiguous. The ambiguous stars are fitted like the young stars, but not used in the analyses by age or Rossby number. The exclusions are listed in Table~\ref{tab:tab}.

We flag accreting stars from the equivalent width of Br$\gamma$, measured relative to field dwarfs of the same $T_{\rm eff}$. Stars whose Br$\gamma$ emission exceeds this reference by at least 1.0~\AA\ are classed as accretors (59 stars in the analyzed sample, all young), and those with an excess of at least 0.3~\AA\ as weak emitters (67 stars; Table~\ref{tab:tab}). Fits of the most heavily veiled, emission-dominated spectra are poorly constrained, and several of them are among the fits we reject after visual inspection, so our youngest bins under-represent sources with the highest accretion rates.

Because RRISA collects observations from many programs, the sample is not limited to members of young associations: it also includes main-sequence field dwarfs, among them planet hosts and radial-velocity targets, some with known ages of several Gyr. We keep these stars because they anchor the main-sequence end of the magnetism--rotation relation. We do not derive ages for these stars, because the Kiel diagram loses its sensitivity to age on the main sequence. Instead, we estimate each star's mass from its position in the Hertzsprung--Russell (HR) diagram and assign it the age at which a star of that mass reaches the ZAMS in the magnetic evolutionary models we adopt (Section~\ref{sec:hr}). These ages are model-dependent lower limits, and the true ages can be older by several Gyr (Appendix~\ref{sec:logg_limits}).

We searched all candidate stars for multiplicity using four kinds of evidence:
\begin{itemize}
\item \textit{Known spectroscopic and eclipsing binaries:} SIMBAD object types \citep{Wenger2000}, the SB9 catalog \citep{Pourbaix2004}, the APOGEE spectroscopic binaries \citep{Kounkel2019,Kounkel2021} and the TESS eclipsing binaries \citep{Prsa2022}.
\item \textit{Unresolved companions in Gaia DR3} \citep{GaiaDR3}: renormalized unit weight error ${\rm RUWE}>1.4$, multi-peak image fraction, duplicated sources, non-single-star orbital and acceleration solutions, and radial-velocity variability.
\item \textit{Resolved companions:} Gaia DR3 neighbors within $1''$ and $2''$, the Washington Double Star catalog \citep{Mason2001}, the Multiple Star Catalog \citep{Tokovinin2018}, Gaia wide binaries \citep{ElBadry2021} and, in Taurus, high-resolution imaging \citep{Kraus2011}.
\item \textit{Double-lined profiles:} the cross-correlation of every IGRINS spectrum with a synthetic template.
\end{itemize}
We remove the 64 stars with high-confidence evidence of spectroscopic binarity. Weaker evidence is flagged in Table~\ref{tab:tab} but not used to remove stars: in the analyzed sample, 24 stars are possible spectroscopic binaries, 122 have visual companions closer than $1''$, and 301 have other indications of multiplicity (mostly Gaia RUWE or wide neighbors). The spectra of these stars show no evidence of contamination by a companion.

We take rotation periods from the homogeneous analysis of TESS light curves \citep{Ricker2015J} by \citet{Boyle2026} or from the literature (references in Table~\ref{tab:tab}). For stars without a published period, we measured one from their TESS light curves using Lomb--Scargle periodograms \citep{Press1989} computed with \textit{Lightkurve} \citep{lightkurve2018}. We then checked each period against the projected rotational velocity. With $R_\star$ from the mass and our $\log g$, the equatorial velocity is $v_{\rm eq}=2\pi R_\star/P_{\rm rot}$, and we reject a period if $v\sin i/v_{\rm eq}<0.15$, or if $v\sin i/v_{\rm eq}>2$ at $v\sin i\geq6$~km~s$^{-1}$ (values of $v\sin i\leq3$~km~s$^{-1}$ are set to 3~km~s$^{-1}$). Because $\sin i\leq1$, $v\sin i$ cannot exceed $v_{\rm eq}$; a much larger ratio means that the period is too long, and a ratio below 0.15 would require an inclination below $9^\circ$, so such periods more likely belong to a neighboring star in the TESS aperture or are aliases. This removes 31 periods. In total, 706 of the 933 stars (76\%) have a period: 428 from \citet{Boyle2026}, 231 from the literature and 47 measured here. Table~\ref{tab:tab} lists the adopted period and its source for each star.

\section{Measuring Magnetic Fields}\label{sec:models}
\subsection{Models of Magnetized Stellar Spectra}\label{sec:grid}
Surface magnetic fields are measured through the Zeeman effect, which splits atomic energy levels by an amount proportional to the Landé $g$-factor of each transition. Because the resulting spectral signatures depend on both the magnetic sensitivity of the transition and the field strength, magnetically sensitive and insensitive lines respond differently to the same magnetic field. By simultaneously modeling both classes of features, magnetic signatures can be disentangled from rotational, thermal, and instrumental broadening, allowing the mean surface magnetic field strength to be inferred directly.

We model the spectra using a grid of synthetic spectra computed with FastSpec \citep{Kochukhov2026FastSpec}, which solves the polarized radiative transfer equation in local thermodynamic equilibrium (LTE) and includes the Zeeman splitting of every atomic line. We use plane-parallel MARCS model atmospheres with solar metallicity \citep{Gustafsson2008}, and for the field dwarfs also at $[{\rm M/H}]=\pm0.25$ and $\pm0.5$ (Section~\ref{sec:logg_hrd}). The grid covers $T_{\mathrm{eff}}=2800$--3900~K in steps of 100~K with $\log g=3.0$--5.5, and $T_{\mathrm{eff}}=4000$--5500~K in steps of 250~K with $\log g=3.0$--5.0, in steps of 0.5~dex in $\log g$ (MARCS provides no $\log g=5.5$ models above 3900~K). At each grid point we compute spectra with uniform radial field strengths of $B=0$, 0.5, 1, 1.5, 2, 2.5, 3, 3.5, 4, 4.5, 5, 6, 7, 8, 10, 12, 14, and 16~kG, with a microturbulent velocity of 1~km~s$^{-1}$ and disk integration over 16 angles. The spectra are computed over 1.461--1.821~$\mu$m and 1.944--2.491~$\mu$m, which covers every IGRINS order in the $H$ and $K$ bands that is not dominated by telluric absorption.

The atomic data in the $K$ band are taken from VALD3 \citep{Ryabchikova2015}. Between 1.50 and 1.70~$\mu$m we use the APOGEE line list \citep{Smith2021apogee} with oscillator strengths recalibrated on CARMENES near-infrared spectra of M dwarfs (Pérez Paolino et al., in prep), and VALD3 data elsewhere in the $H$ band. Landé factors are taken from VALD where available and computed in LS coupling otherwise. For the K~\textsc{i} and Mg~\textsc{i} lines in the $H$ band that enter the Paschen--Back regime at kilogauss fields we use the full Paschen--Back splitting patterns \citep[e.g.,][]{kochukhov_paschen-back_2008, stift_modelling_2008}. The molecular opacity includes CO and OH from HITEMP \citep{Rothman2010}, H$_2$O from the ExoMol POKAZATEL line list \citep{Polyansky2018}, and FeH, CN, and HF from ExoMol \citep{Tennyson2020}, together with H$_2$ collision-induced absorption and the hydrogen Brackett and Pfund lines. 

For each grid point and field strength we convolve the spectrum with a rotational profile (linear limb darkening coefficient 0.6) for a set of $v\sin i$ values from 0 to 100~km~s$^{-1}$, and with a Gaussian instrumental profile for each IGRINS order. Model spectra are interpolated bilinearly in $T_{\mathrm{eff}}$ and $\log g$, quadratically in $v\sin i$, and linearly between neighboring field strengths to reduce interpolation error.

No macroturbulence is included, so any non-rotational broadening is absorbed in $v\sin i$. Values of $v\sin i\leq3$~km~s$^{-1}$ are therefore treated as upper limits. The grid is computed at solar metallicity, appropriate for members of young associations (e.g., $[{\rm Fe/H}]=-0.01\pm0.05$ in Taurus--Auriga; \citealt{DOrazi2011}). For stars that depart from it, fits of synthetic spectra with $[{\rm M/H}]=\pm0.25$ and $\pm0.5$ using the solar grid show that $\log g$ is the most affected parameter, shifted in individual test cases by $-0.5$ to $-0.7$~dex for $[{\rm M/H}]=+0.5$ and by $+0.4$ to $+0.7$~dex for $-0.5$ (about half as much for $\pm0.25$). $T_{\rm eff}$ changes by $\lesssim90$~K below 4000~K and by up to 330~K at 4500~K, and metal-rich spectra acquire spurious fields of up to $\sim0.9$~kG, and metal-poor spectra acquire spurious veiling ($r_H$ up to 0.22). For the main-sequence field dwarfs we therefore computed additional grid layers at $[{\rm M/H}]=\pm0.25$ and $\pm0.5$ and fit the metallicity, with $\log g$ constrained by the value from the HR diagram (Section~\ref{sec:logg_hrd}). As these stars show no significant extinction, these gravities derived from the stellar luminosity and temperature combined with evolutionary models are more accurate than spectroscopic gravities and allow us to constrain metallicity independently of $\log g$.

\begin{figure*}
\centering
    \includegraphics[width=\linewidth,height=1\textheight,keepaspectratio]{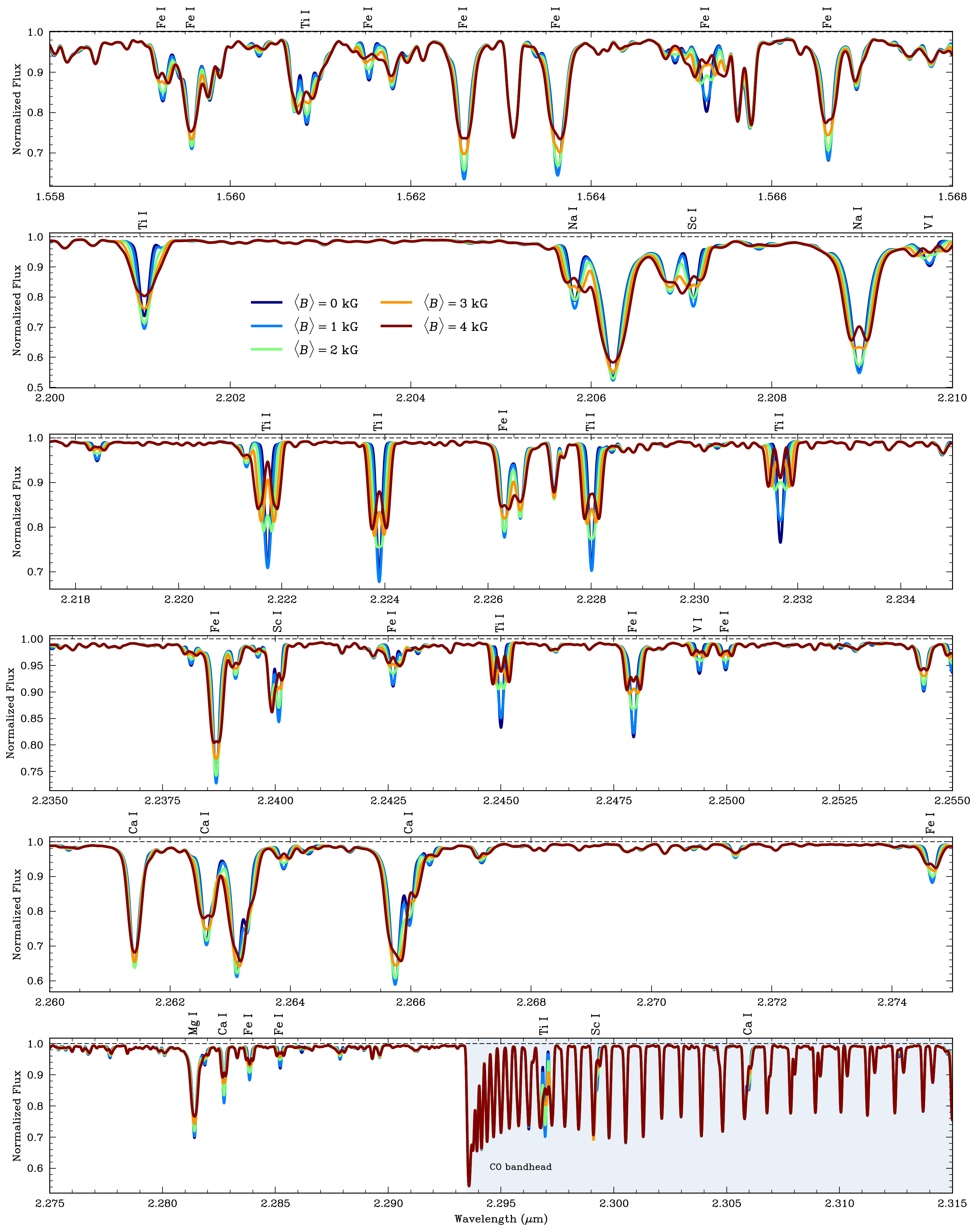}
\caption{\textbf{Model spectra with $T_{\mathrm{eff}} = 4000$~K, $\log g = 4.0$, and $v\sin i=10$~km~s$^{-1}$ showing the effect of increasing surface magnetic field strengths $\langle B\rangle$}. Each panel displays synthetic spectra computed for 0, 1, 2, 3, and 4~kG using the same atmospheric parameters. Increasing the field broadens the magnetically sensitive lines and increases their equivalent widths. Vertical labels mark representative features, and the shaded region highlights the CO bandheads near $2.29$--$2.32~\mu$m. }\label{fig:comp}
\end{figure*}

Figure~\ref{fig:comp} illustrates how increasing magnetic field strength modifies stellar spectra. Zeeman splitting spreads the absorption of a line over several components, which reduces the saturation of strong lines and increases their equivalent widths (Zeeman intensification). Whether the core of a given line becomes deeper or shallower depends on its splitting pattern, on $v\sin i$, and on the spectral resolution. As the field strength increases, the unresolved Zeeman components broaden the absorption profile (Zeeman broadening), and at sufficiently large field strengths the individual $\pi$ and $\sigma$ components become resolved, producing visibly split line profiles. Because the magnitude of these effects depends on each transition’s Landé $g$-factor, different lines exhibit markedly different responses to the same magnetic field. Simultaneously fitting this ensemble of behaviors provides substantially stronger constraints on the surface magnetic field than any individual feature alone.

In the near-infrared, continuum excess emission from warm dust in the inner disk reduces the depth of absorption lines and makes them appear weaker than in the spectrum of a comparable star without a disk. This is an important consideration for the youngest members of our sample, which are the most likely to have such disks. We characterize the excess continuum emission in our models by introducing constant veiling terms following \citet{Hartigan1991}:

\begin{equation}
F_{\lambda,\mathrm{obs}} = \frac{F_{\lambda,\mathrm{phot}} + r_{H/K}}{1 + r_{H/K}}
\end{equation}

\noindent
where $r_{H/K}$ represents the continuum veiling at $H$ or $K$ band. Although veiling exhibits wavelength dependence \citep[e.g.,][]{Dodin2013}, including in IGRINS spectra of young stars \citep{lopez2021, Kidder2021}, we adopt, as an approximation, a constant value within each band, fitted separately in $H$ and $K$.

We describe the magnetic field as a distribution over the visible surface: a fraction $f_0=1-f_1-f_2$ of the surface is field-free, and fractions $f_1$ and $f_2$ carry fields $B_1\le B_2\le16$~kG. The model spectrum is the area-weighted sum of the corresponding single-field spectra, and the quantity we report is the mean field $\langle B\rangle=f_1B_1+f_2B_2$ (Section~\ref{sec:singlecomp}). The prior is uniform in $\langle B\rangle$. The free parameters of each fit are therefore $T_{\mathrm{eff}}$, $\log g$, $v\sin i$, $r_H$, $r_K$, the fractional model uncertainties $k_H$ and $k_K$ (Section~\ref{sec:fitting}), and $f_1$, $f_2$, $B_1$, and $B_2$. For the field dwarfs, $[{\rm M/H}]$ is also free and $\log g$ is constrained by the HR diagram (Section~\ref{sec:logg_hrd}). The radial velocity is measured separately in each band by cross-correlation with the model, refined after a first fit, and held fixed during sampling.

\subsection{Fitting Methodology}\label{sec:fitting}
In each order of the IGRINS spectra, we mask the first and last 80 pixels, pixels flagged by the pipeline, pixels where the telluric absorption is deeper than 20\%, and the hydrogen Brackett lines ($\pm150$~km~s$^{-1}$); orders with fewer than 300 remaining pixels are not used. Each order is normalized by an asymmetric least-squares (ALS) pseudo-continuum \citep{Baselineals}, which follows the upper envelope of the spectrum with a smoothing length that is constant in velocity.

We fit both bands together, with a likelihood that treats two groups of pixels differently. The first group are magnetically sensitive windows where a 2~kG field changes the model spectrum by more than 3\% of the continuum (171 windows in the $H$ band and 106 in the $K$ band); they carry the field information, and within each window the line depths may scale by up to 10\% to absorb errors in the atomic data \citep[as in][]{Reiners2022}. All other data points constrain $T_{\mathrm{eff}}$, $\log g$, $v\sin i$ and the veiling. Because their residuals are dominated by model imperfections rather than noise, they are fitted with a fractional model uncertainty $k_{H,K}$ and given a lower weight. We sample the posterior with the nested-sampling code \textit{dynesty} \citep{DynestyZenodo, Speagle2020, Skilling2004, Skilling2006}, with priors uniform within $\pm400$~K, $\pm0.5$~dex and $\pm15$~km~s$^{-1}$ of an initial optimized solution in $T_{\mathrm{eff}}$, $\log g$ and $v\sin i$, and between 0 and 4 in $r_H$ and $r_K$. For the field dwarfs, the prior on $\log g$ is the Gaussian of Section~\ref{sec:logg_hrd}, and that on $[{\rm M/H}]$ is uniform within $\pm\max(0.1,5\sigma)$~dex of the initial solution ($\sigma$ its uncertainty there), widened to the nearest grid layers and limited to $-0.5$ to $+0.5$.

Because Zeeman splitting scales as $\lambda^2$, the $H$ band is less sensitive to magnetic broadening than the $K$ band and provides complementary constraints on the stellar parameters. It contains many temperature-sensitive lines, for example Fe~\textsc{i} at 1.5626 and 1.5636~$\mu$m together with OH at 1.5631 and 1.5632~$\mu$m, whose opposite temperature sensitivities constrain $T_{\mathrm{eff}}$ \citep{Tang2024}. In \citet{PerezPaolino2025b}, we showed that simultaneously fitting the $H$ and $K$ bands substantially reduces the degeneracies between temperature, rotation, and magnetic field strength compared to fitting the $K$ band alone. All parameters are therefore determined jointly from both bands, except for the veiling and the model-uncertainty term that are separate for each band. Because the synthesis accounts for the depths at which the lines of each band form, a remaining inconsistency between the $H$- and $K$-band spectra would point to deficiencies in the model atmospheres or the line data, and is absorbed in the fit by the model-uncertainty terms $k_H$ and $k_K$.

\begin{figure*}
\centering

\includegraphics[width=\linewidth,height=1\textheight,keepaspectratio]{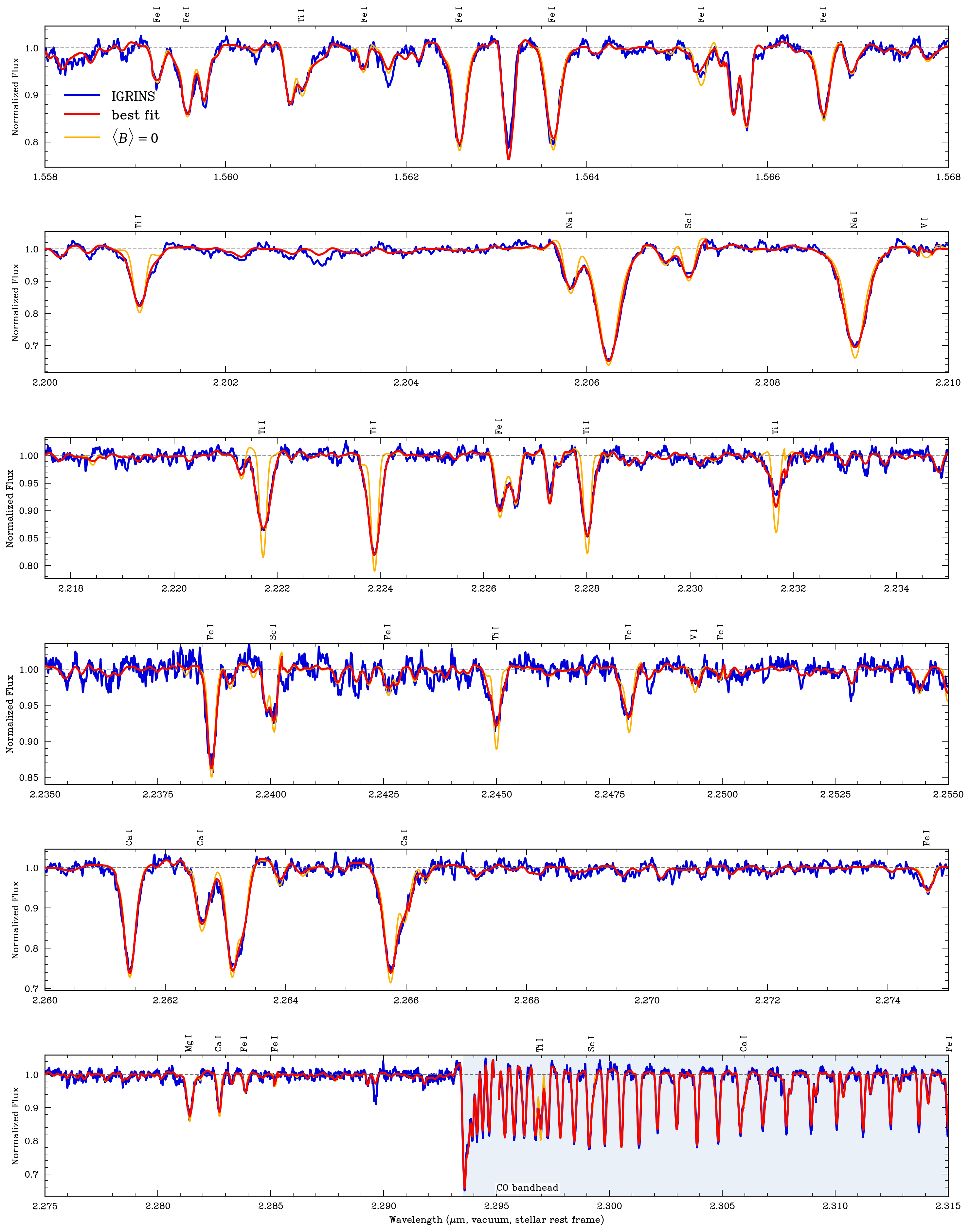}
\caption{\textbf{Example fit of the IGRINS spectrum of [T64]~3 in the spectral windows of Figure~\ref{fig:comp}.} The observed spectrum is shown in dark blue and the best-fitting model in red; the orange curve is the same model with $\langle B\rangle=0$ and all other parameters unchanged. The fit gives $T_{\mathrm{eff}}=3733$~K, $\log g=4.12$, $v\sin i=12.4$~km~s$^{-1}$, and $\langle B\rangle=2.05\pm0.26$~kG. Line labels mark the magnetically sensitive features, and the shaded region shows the CO bandheads. Wavelengths are in vacuum and in the stellar rest frame.}
\label{fig:fit}
\end{figure*}

\begin{figure*}
\centering
\includegraphics[width=1\linewidth]{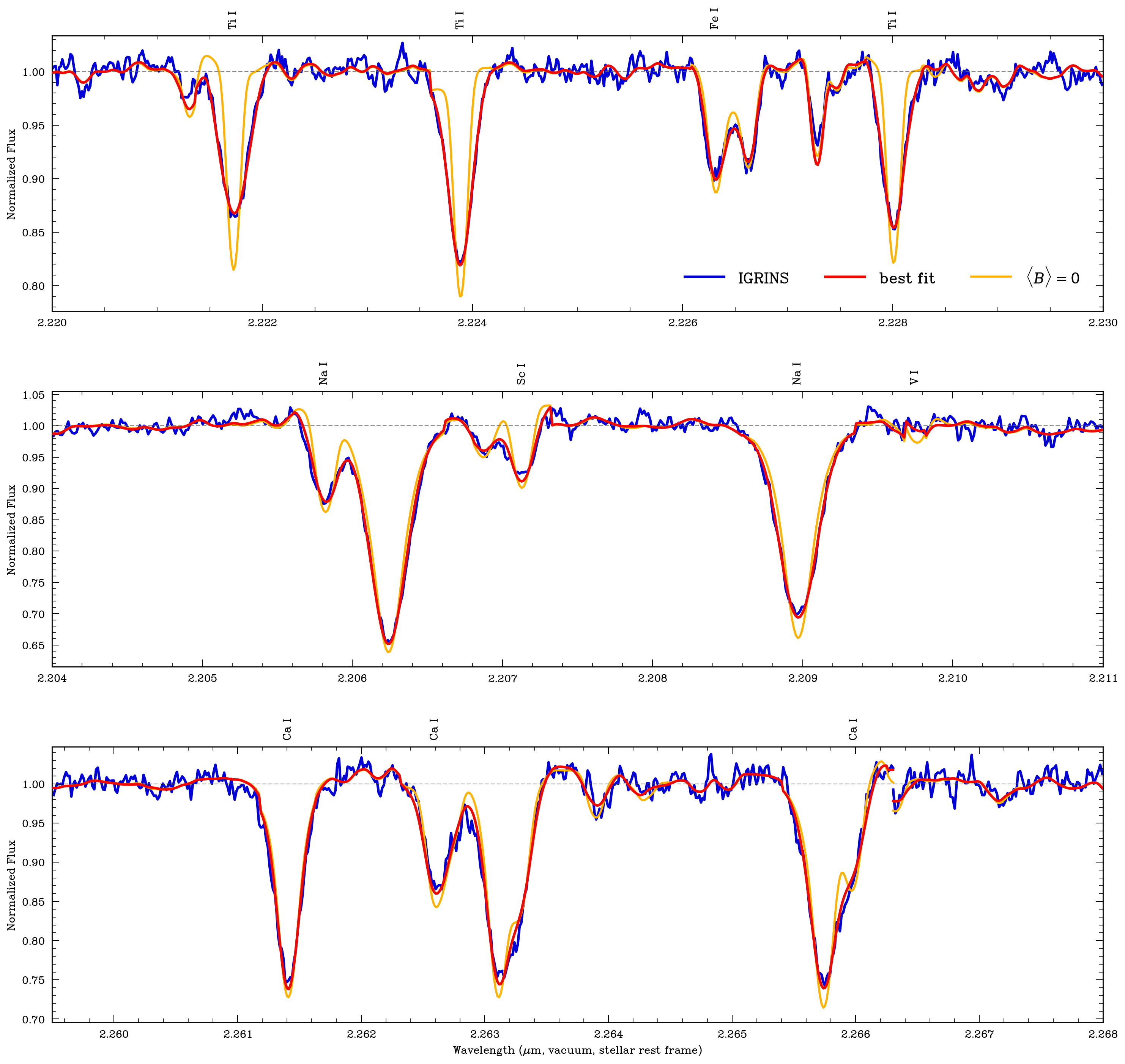}
\caption{\textbf{Close-up of magnetically sensitive lines in [T64]~3.} \textit{Top:} Ti~\textsc{i} lines between 2.220 and 2.230~$\mu$m. \textit{Middle:} the Na~\textsc{i} doublet at 2.206 and 2.209~$\mu$m. \textit{Bottom:} the Ca~\textsc{i} lines at 2.261--2.266~$\mu$m. Colors as in Figure~\ref{fig:fit}. The model with $\langle B\rangle=0$ (orange) predicts deeper and narrower line cores than observed, most clearly in the Ti~\textsc{i} lines; the best fit ($\langle B\rangle=2.05$~kG) reproduces the Zeeman-broadened profiles.}\label{fig:zoom}
\end{figure*}

Figure~\ref{fig:fit} shows a fit in the spectral windows of Figure~\ref{fig:comp}, and Figure~\ref{fig:zoom} shows the magnetically sensitive Ti~\textsc{i}, Na~\textsc{i}, and Ca~\textsc{i} lines in more detail. The uncertainties for each star are given in Table~\ref{tab:tab}, both as posterior percentiles and as realistic uncertainties that include systematic floors (Section~\ref{sec:uncertainties}). We also note that the veiling parameters for the $H$ and $K$ bands should not be interpreted as a measure of the excess emission due to accretion or disk emission alone, as they likely absorb some of the variation in the fits from, for example, continuum normalization. This is discussed further in Appendix~\ref{sec:veiling}.

\begin{deluxetable*}{lcl}
\tabletypesize{\footnotesize}
\tablecaption{\textbf{Summary of the parameters inferred for each star in our sample.} The full electronic table is available online. It lists all 1,072 stars, including the excluded fits. Fitted quantities are given as the posterior median with the 16th and 84th percentiles; for $T_{\rm eff}$, $\log g$, $v\sin i$, the veiling and $\langle B\rangle$ the table also gives realistic uncertainties that include systematic floors.} \label{tab:tab}
\tablehead{\colhead{Quantity} & \colhead{Unit} & \colhead{Description}}
\startdata
Name & \nodata & \tdesc{SIMBAD main identifier} \\
Gaia DR3 & \nodata & \tdesc{Gaia DR3 source identifier} \\
Epoch, telescope & \nodata & \tdesc{IGRINS observation used, telescope, and defocus-period flag} \\
S/N$_H$, S/N$_K$ & \nodata & \tdesc{Signal-to-noise ratio per resolution element} \\
$T_{\mathrm{eff}}$ & K & \tdesc{Effective temperature} \\
$\log g$ & dex (cgs) & \tdesc{Surface gravity; for field dwarfs, constrained by the HR diagram (flag)} \\
$[{\rm M/H}]$ & dex & \tdesc{Metallicity (field dwarfs with an HR-diagram gravity)} \\
$v\sin i$ & km\,s$^{-1}$ & \tdesc{Projected rotational velocity} \\
$v_r$ & km\,s$^{-1}$ & \tdesc{Barycentric radial velocity} \\
$r_H$, $r_K$ & \nodata & \tdesc{$H$- and $K$-band veiling} \\
$k_H$, $k_K$ & \nodata & \tdesc{Fractional model uncertainty in each band} \\
$f_1$, $B_1$, $f_2$, $B_2$ & Dimensionless, kG & \tdesc{Filling factors and field strengths of the two magnetic components} \\
$\langle B\rangle$ & kG & \tdesc{Mean surface field, $f_1B_1+f_2B_2$} \\
Grid flag & \nodata & \tdesc{Posterior at a grid edge} \\
$M_\star$ & M$_\odot$ & \tdesc{Stellar mass} \\
Age & Myr & \tdesc{Stellar age, with a flag for stars at or beyond the ZAMS (lower limits)} \\
$P_{\mathrm{rot}}$ & days & \tdesc{Stellar rotation period} \\
Source & \nodata & \tdesc{Source of the rotation period} \\
Youth class, group & \nodata & \tdesc{Young, main-sequence field dwarf or ambiguous, with the group membership and its literature age} \\
$\log L$, $M_{\rm HRD}$ & L$_\odot$, M$_\odot$ & \tdesc{Luminosity (Gaia DR3 parallax, 2MASS $K_s$, bolometric correction) and HR-diagram mass} \\
$\tau_c$ & days & \tdesc{Convective turnover time (YAPSI; \citealt{Spada2017}) at the mass and age of the star} \\
$Ro$ & \nodata & \tdesc{Rossby number, $P_{\rm rot}/\tau_c$ with the YAPSI $\tau_c$} \\
$\tau_{c,{\rm W}}$, $Ro_{\rm W}$ & days, \nodata & \tdesc{Turnover time of \citet{Wright2018} at the stellar mass and the corresponding Rossby number, used in the analyses} \\
Binary class & \nodata & \tdesc{Multiplicity flag and Gaia DR3 RUWE (Section~\ref{sec:sample})} \\
EW(Br$\gamma$), accretion flag & \AA & \tdesc{Br$\gamma$ equivalent width (negative in emission) and accretion class: accretor (emission at least 1.0~\AA\ above the field-dwarf reference at $\geq5\sigma$) or weak emission (at least 0.3~\AA\ at $\geq3\sigma$; Section~\ref{sec:sample})} \\
Exclusion & \nodata & \tdesc{Reason for exclusion from the analysis (Section~\ref{sec:sample})}
\enddata
\tablecomments{Rotation periods are from \citet{Boyle2026}, from this work (TESS Lomb--Scargle periodograms), or from the literature: \citealt{Popinchalk2021,AstudilloDefru2017,Rebull2020,Shan2024,Rebull2018,Reinhold2020,Newton2017,wright_stellar-activity-rotation_2011,Hojjatpanah2020,Colman2024,Norton2007,Messina2010,Newton2016,Messina2017,Rodriguez2017,Heinze2018,Oelkers2018,Bohigas2020,Raetz2020,Zhang2020,Kounkel2022,Fuhrmeister2022,Rebull2022,Bowler2023,Lu2024,Zhang2024,Lin2025, Grankin2008,Hartman2011,Watson2006,Fetherolf2023,Douglas2019,Herbst2002,Medina2020,Newton2018,Rampalli2021,Rebull2016}, \mbox{\citealt{Distefano2023}}. Realistic uncertainties combine half the 16--84\% posterior width in quadrature with systematic floors: 60~K in $T_{\rm eff}$ (100~K below 3300~K), 0.05~dex in $\log g$, the larger of 1~km~s$^{-1}$ and 5\% in $v\sin i$, $0.05+10\%$ in the veiling, and 0.15~kG and 10\% (in quadrature) in $\langle B\rangle$.}
\end{deluxetable*}

\subsection{Uncertainties}\label{sec:uncertainties}
The posterior widths of the fit reflect the statistical uncertainty of the fit, but not the systematic errors of the model spectra or of the data processing. They are small: the median half-widths of the 16--84\% intervals are 5~K in $T_{\rm eff}$, 0.02~dex in $\log g$, 0.15~km~s$^{-1}$ in $v\sin i$, 0.01 in the veiling and 0.08~kG in $\langle B\rangle$. For every star we therefore also give realistic $1\sigma$ uncertainties, which combine half the 16--84\% width in quadrature with a systematic floor: 60~K in $T_{\rm eff}$ (100~K below 3300~K), 0.05~dex in $\log g$, the larger of 1~km~s$^{-1}$ and 5\% in $v\sin i$, $0.05+10\%$ in the veiling, and 0.15~kG and 10\% (in quadrature) in $\langle B\rangle$. The realistic uncertainties are used in all figures and in the inference of masses and ages. We calibrated the floors with the tests described in Section~\ref{sec:logg_hrd} and Appendix~\ref{sec:unc_tests}.

\subsection{Surface Gravity Systematics}\label{sec:logg_hrd}
The gravities are used to determine Kiel-diagram ages, so we tested them against two independent estimates. We placed each star in the HR diagram (HRD) with the magnetic tracks of an updated version of the \citet{Feiden2016} models (Section~\ref{sec:hr}; hereafter the updated F16 models) to obtain $\log g_{\rm HRD}$ (Appendix~\ref{sec:unc_tests}). For the main-sequence stars, we calculated luminosities from the Gaia DR3 parallax, $K_s$ and a bolometric correction. For the young stars, we used SED fits with free extinction, since $K_s$ flux can include disk emission. The median of $\log g-\log g_{\rm HRD}$ is $-0.05\pm0.01$~dex for the 224 field dwarfs at or above 3500~K and $-0.06\pm0.03$~dex for the 69 young stars without accretion, strong veiling, infrared excess or poor astrometry. The scatter of the field dwarfs, 0.14~dex, is mostly due to metallicity: for the 163 with a literature metallicity on the scale of \citet{Mann2015ApJ}, metal-rich stars have too low a gravity in our solar-metallicity fits ($r=-0.64$), and removing this trend leaves 0.11~dex. Below 3500~K the scatter is 0.28~dex and the trend reverses, probably because the HRD gravities, which use solar-metallicity tracks, also depend on [M/H].

Additionally, 44 young  stars have dynamical masses from disk rotation or orbits \citep[mostly from][]{Flores2022,Braun2021,Towner2025}. Combined with radii from the SED fits they give dynamical gravities. The median difference between spectroscopic and dynamical gravities is $+0.01\pm0.02$~dex and the robust scatter 0.11~dex. Removing the errors of the radii (0.09~dex) and masses (0.03~dex) leaves about 0.06~dex for our gravities. Therefore, we adopt a  0.05~dex systematic floor for $\log g$.

We fit the field dwarfs with a Gaussian prior on $\log g$ centered on $\log g_{\rm HRD}$, with a width equal to its uncertainty but at least 0.03~dex, and $[{\rm M/H}]$ free, using grid layers from $-0.5$ to $+0.5$ (tests in Appendix~\ref{sec:unc_tests}). The quoted $\log g$ of these stars is the resulting posterior, with the same 0.05~dex realistic floor. This changes $\langle B\rangle$ by a median of $-0.07$~kG (robust scatter 0.15~kG), well within the uncertainties. At or above 3500~K the fitted metallicities agree with the literature to within 0.04~dex (scatter 0.10~dex), while below 3500~K they are 0.25~dex lower, with a scatter of 0.26~dex. The young stars are fitted at solar metallicity, and six field dwarfs keep their solar-metallicity fits, five without an HRD gravity and one whose fit with this prior failed.

\subsection{Interpretation of the mean field $\langle B\rangle$}\label{sec:singlecomp}

Zeeman broadening and intensification of unpolarized (Stokes-$I$) line profiles respond to the strength of the field in the line-forming layers but not to its polarity. They therefore measure the mean field modulus over the visible hemisphere, weighted by surface area and brightness, usually written $\langle B\rangle=\sum_i B_i f_i$, where $f_i$ is the fraction of the visible surface covered by field strength $B_i$ \citep[e.g.,][]{kochukhov2021,Reiners2022}. Throughout this work, the measured field is this disk-averaged quantity, not a local field strength. Different distributions of $f_i$ and $B_i$ with the same $\langle B\rangle$ produce different line profiles \citep{kochukhov2021}.

By simultaneously fitting separate magnetic components for the photosphere and starspots, \citet{PerezPaolino2025separating} found that typical PMS stars possess photospheric field strengths of only $\sim1$~kG, while the starspots host much stronger fields of $\sim$2--4~kG covering roughly half of the visible stellar surface. The mean field $\langle B\rangle$ therefore averages over both components but does not describe a uniform field across the stellar surface. The values of $\langle B\rangle$ presented throughout this work should be read as this disk-averaged quantity, which can be compared directly with previous Zeeman broadening studies that model a distribution of field strengths \citep[e.g.,][]{JohnsKrull1999b,johnskrull_magnetic_2007,kochukhov2021}, while the underlying stellar surface is likely highly structured.

Many previous measurements of young stars model the spectrum with a single field strength covering the visible surface \citep[e.g.,][]{lopez2021,Flores2022,flores_ishell_2024, Myself_rotation, Flores2026}. This parameter is the uniform field that best reproduces the Zeeman broadening and intensification of the lines. For a uniform field it equals $\langle B\rangle$, but when the surface has a distribution of field strengths the two differ: the Zeeman components of a line are displaced in proportion to the local field, so the broadening depends on higher moments of the distribution than the mean, and a single-field fit returns a value between $\langle B\rangle$ and the root-mean-square field $(\sum_i f_i B_i^2)^{1/2}$. In injection tests with $\langle B\rangle=2$--3\,kG distributed over 0/2/4\,kG, 0/2/4/6\,kG, 0/4\,kG and uniformly over 0--4\,kG ($v\sin i=6$--12\,km\,s$^{-1}$), a single-field fit returns 0.10--0.19\,kG more than $\langle B\rangle$, and 0.63\,kG more for the 0/4\,kG distribution, always between $\langle B\rangle$ and the root-mean-square field, while our multi-component model recovers $\langle B\rangle$ within 0.07\,kG for the unveiled cases and 6--10\% low for the two veiled cases with strong components. Applying both models to the same spectra shows the size of the difference for real stars. For the 933 stars of our final sample, the single-field fit gives a stronger field than $\langle B\rangle$ for 75\% of the stars, by a median of 0.14\,kG, but the excess is larger than 0.42\,kG for 10\% of the stars and larger than 0.5\,kG for 61 stars (7\%). The size of the disagreement also depends on $v\sin i$, with the median excess being 0.09\,kG below 10\,km\,s$^{-1}$ and 0.25\,kG at 10--20\,km\,s$^{-1}$, while the largest values reach 1.1\,kG at 10--30\,km\,s$^{-1}$ and 1.6\,kG at 46\,km\,s$^{-1}$. $T_{\rm eff}$ and $\log g$ hardly change (median differences of $-2$\,K and $+0.03$\,dex). A single-field value is therefore not directly comparable with $\langle B\rangle$: on the same spectra it is higher by an amount that depends on the spread of field strengths across the surface and on $v\sin i$.

\section{Stellar Structure and Magnetism}\label{sec:hr}

\subsection{Placing Magnetic Stars in the Kiel Diagram}
\begin{figure*}
\centering
\includegraphics[width=\linewidth,height=0.82\textheight,keepaspectratio]{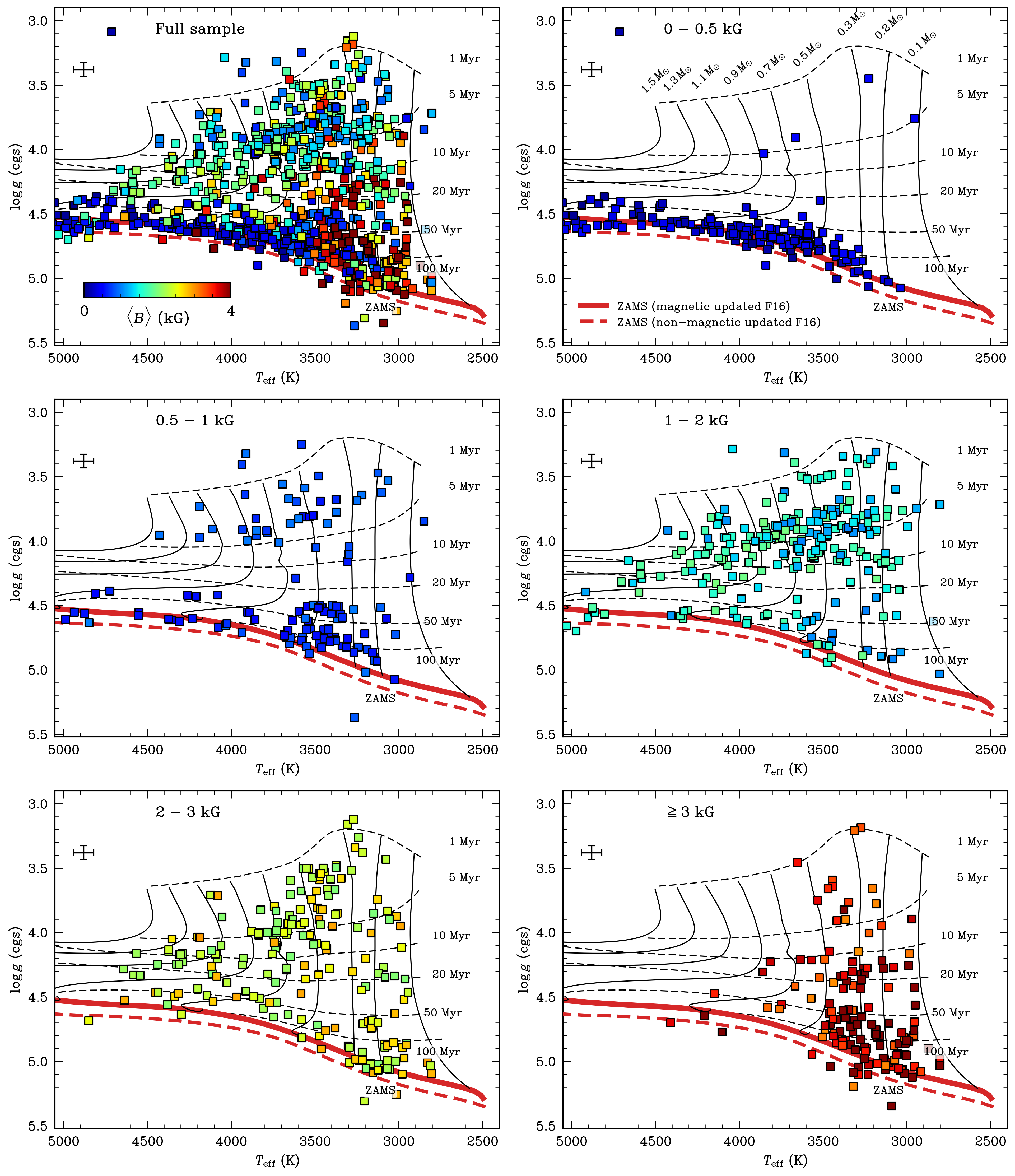}
\caption{\textbf{Kiel diagram showing magnetic field strengths across the pre-main sequence.} Each panel shows stars in the $T_{\mathrm{eff}}$--$\log g$ plane, colored by their measured mean magnetic field strength, $\langle B\rangle$, and overlaid on the updated F16 magnetic evolutionary models (G.~A.~Feiden, private communication). Evolutionary tracks are shown for masses of 0.1, 0.2, 0.3, 0.5, 0.7, 0.9, 1.1, 1.3, and 1.5 $M_{\odot}$. The top-left panel shows the full sample, while the remaining panels divide the stars into magnetic-field bins of $0$--$0.5$, $0.5$--$1$, $1$--$2$, $2$--$3$, and $\geq3$~kG. Black dashed curves mark the 1, 5, 10, 20, 50, and 100~Myr isochrones. The thick red curve indicates the zero-age main sequence of the magnetic tracks, and the dashed red curve that of the non-magnetic updated F16 tracks. The cross in the upper left of each panel shows the typical 1$\sigma$ uncertainty (60~K in $T_{\rm eff}$, 0.05~dex in $\log g$). Field dwarfs are plotted at their gravities constrained by the HR diagram (Section~\ref{sec:logg_hrd}).}\label{fig:mag_hr}
\end{figure*}

To place the observed magnetic field strengths in an evolutionary context, we first locate each star in the Kiel diagram. Figure~\ref{fig:mag_hr} shows our sample overlaid on the magnetic evolutionary tracks and isochrones of an updated version of the \citet{Feiden2016} models (G.~A.~Feiden, private communication). They use the same physics as \citet{Feiden2016}, except that the surface magnetic field is reset at every time step to the value in equipartition with the photospheric gas pressure, whereas the 2016 models adopted a field tuned to equipartition at 10~Myr. These models account for the structural effects of magnetic inhibition of convection, which inflates stellar radii and alters inferred masses and ages relative to non-magnetic models \citep[e.g.,][]{Jackson2014b, Somers2017b, PerezPaolino2024, Cao2025}. Recent comparisons with dynamical masses in Upper Sco suggest that the \citet{Feiden2016} models currently provide the best empirical agreement among available evolutionary calculations \citep{Towner2025}, and help reduce age and mass biases in star-forming regions \citep{PerezPaolino2025b}. On these models, our final sample spans masses of approximately $0.1$–$1.3\ M_\odot$ and evolutionary stages from $\lesssim1$ Myr to the ZAMS.

Alongside the evolutionary tracks and isochrones, we also indicate the location of the ZAMS for both the magnetic (solid curve) and the non-magnetic (dashed curve) updated F16 tracks, which was identified using the transition from gravitational contraction to sustained hydrogen burning. For each evolutionary track, we computed the total nuclear luminosity as the sum of the contributions from the pp-I, pp-II, pp-III, CNO, triple-$\alpha$, and helium-burning reactions, and compared it to the total stellar luminosity,
\begin{equation}
L_{\rm tot} = L_{\rm nuc} + L_{\rm grav}.
\end{equation}
We defined the ZAMS as the first model for which nuclear energy generation contributed at least 99\% of the total luminosity,
\begin{equation}
\frac{L_{\rm nuc}}{L_{\rm tot}} \ge 0.99,
\end{equation}
indicating that gravitational contraction had become negligible.

Because stellar structure changes systematically across the PMS, one may expect magnetic properties to evolve as stars move through the Kiel diagram. Indeed, \citet{gregory_can_2012} argued that large-scale magnetic topology should depend on stellar position in the HR diagram. Motivated by this broader connection between stellar structure and magnetism, we examine in Figure~\ref{fig:mag_hr} how the observed mean magnetic field strengths are distributed across the Kiel diagram with each panel corresponding to a different range of field strengths. The stars with the weakest fields ($\langle B\rangle \leq 0.5$~kG) lie almost exclusively near the ZAMS. Many of them are main-sequence field dwarfs whose true ages may be substantially older (Appendix~\ref{sec:logg_limits}) and whose gravities are set mainly by the HR diagram (Section~\ref{sec:logg_hrd}). Stars between 0.5 and 1.0~kG follow the same pattern, with  most stars at ages $\ge 50$~Myr and a smattering of stars at ages $\le 10$~Myr. By contrast, stars with $1 \leq \langle B\rangle \leq 3$~kG concentrate on the pre-main sequence at ages of $\sim1$–30~Myr. Stars with $\langle B\rangle \geq 3$~kG are mostly low-mass stars near the ZAMS, many of them rapid rotators. Although the boundaries between the magnetic-field bins are arbitrary, the overall distribution suggests that magnetic field strength depends systematically on evolutionary state, and in particular differs between pre-main-sequence stars and stars at or near the main sequence, broadly consistent with the idea proposed by \citet{gregory_can_2012} that stellar magnetic properties are linked to internal structure.

\subsection{Trends with Mass and Age}

\begin{figure*}
\centering
\includegraphics[width=1\linewidth]{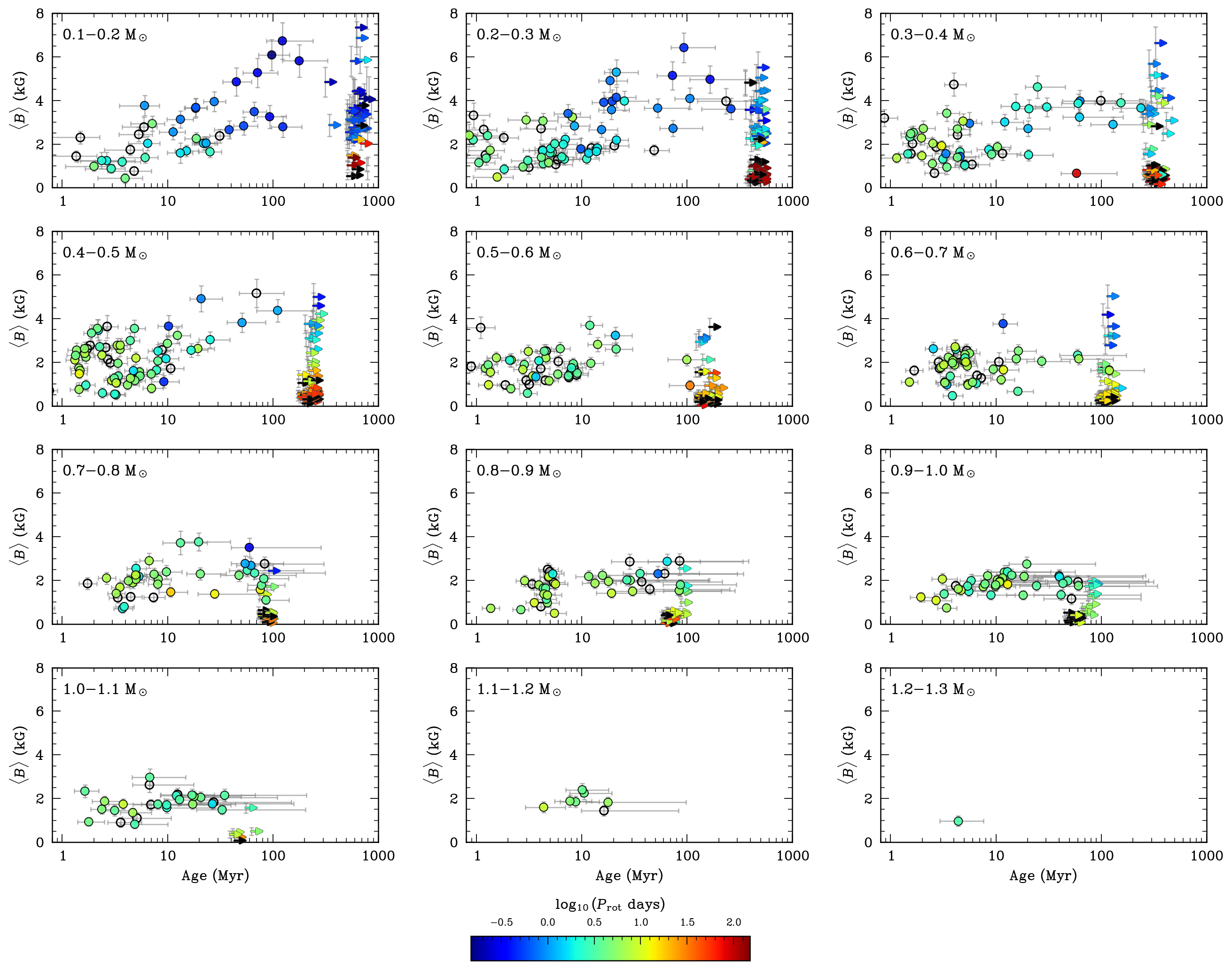}
\caption{\textbf{Magnetic field evolution as a function of age and rotation, binned by stellar mass.} Plotted are the $\langle B\rangle$ values for each star as a function of age in 0.1 $M_{\odot}$ mass bins from 0.1 $M_{\odot}$ to 1.3 $M_{\odot}$. Points are colored by the logarithm of the rotation period, $\log_{10}(P_{\mathrm{rot}}/{\rm days})$, while stars without measured rotation periods are marked with white open circles. Right-pointing arrows mark stars at or below the ZAMS, including all main-sequence field dwarfs, whose ages are lower limits (Appendix~\ref{sec:logg_limits}); black arrows are such stars without a rotation period. Error bars are the adopted 1$\sigma$ uncertainties.}
\label{fig:mag_hr_2}
\end{figure*}

We now infer stellar masses and ages for each star to quantify how magnetic field strength evolves across the pre-main sequence. To accomplish this, we interpolated the grid of the updated F16 models, then propagated $T_{\mathrm{eff}}$ and $\log g$ into mass and age distributions through an MCMC \citep{Foreman-Mackey2013} sampler for every star in our sample, yielding posterior distributions from which median values and 16th and 84th percentiles were extracted. For any star whose measured surface gravity exceeds the ZAMS value at its $T_{\rm eff}$ (i.e., at ages older than the ZAMS), we assigned it the age value at the ZAMS corresponding to its effective temperature and flagged the source accordingly, while stars with $\log g$ below the ZAMS value (younger than the ZAMS) were left unchanged. This procedure is described in Appendix~\ref{sec:logg_limits}. For the main-sequence field dwarfs (Section~\ref{sec:sample}), whose gravities are set by the HR-diagram value (Section~\ref{sec:logg_hrd}), we instead adopt the mass from the HR diagram and assign the ZAMS age at that mass as a lower limit. In practice, every star at or below the ZAMS is plotted at its ZAMS age in Figure~\ref{fig:mag_hr_2}, and the field dwarfs are shown in their own panel of Figure~\ref{fig:B_ro_age}. The updated models show jumps at 0.01--0.1~Myr, where the magnetic field is switched on, and some residual numerical noise at 1--5~Myr (G.~A.~Feiden, private communication). None of our stars is younger than 0.6~Myr and 11 are younger than 1~Myr; the 189 young stars with ages of 1--5~Myr may carry this additional model noise in their individual ages.

In Figure~\ref{fig:mag_hr_2}, we show the evolution of magnetic field strength as a function of stellar age, separated into twelve mass bins spanning 0.1–1.3~$M_{\odot}$ in 0.1~$M_{\odot}$ intervals, with points colored by stellar rotation period (Section~\ref{sec:sample} and Table~\ref{tab:tab}). For stars with $M\leq1~ M_{\odot}$ we see that the upper bound of magnetic field strength at every age first increases during the first $\sim$10~Myr. This rise accompanies the contraction of the stars, and for the saturated stars it follows the energy-flux scaling of \citet{Christensen2009Nature} (Section~\ref{sec:christensen}). Stars in this range begin with average field strengths of $\langle B\rangle \approx 1~\mathrm{kG}$, which increase with age to reach maxima in the range $2~\mathrm{kG} \leq \langle B\rangle \leq 4~\mathrm{kG}$.

The age at which the magnetic field peaks depends systematically on stellar mass. Lower-mass stars ($0.3$–$0.5~M_{\odot}$) reach their maximum field strengths at ages of a few tens of Myr, whereas at $0.5$--$0.9~M_{\odot}$ the highest fields, $\sim$2--3.5~kG, are already reached by $\sim$5--10~Myr and change little afterwards. Once the stars reach a specific mass-dependent age, their magnetic field strengths appear to separate by rotation period, with faster rotators having stronger  fields. For stars over 1~$M_{\odot}$ we do not find evidence for such a growth phase, with these objects instead exhibiting fields of $\sim$1--2.5~kG already at $\sim$2~Myr, the youngest ages sampled at these masses. This trend likely results from the more rapid internal evolution of higher-mass PMS stars, allowing them to reach higher surface magnetic field strengths earlier. Consequently, our sample is inherently biased toward structurally more evolved, though still young in absolute age, higher-mass stars. Stars in this mass range will have evolved structurally to a substantial degree by 1~Myr, so it is likely that the flat $\langle B\rangle$~vs.~age relationship is the result of a selection bias due to the lack of younger sources. 

Figure~\ref{fig:mag_hr_2} also shows period stratification among stars at or near the ZAMS. Stars with the longest rotation periods cluster at low magnetic field strengths ($\langle B\rangle \lesssim 0.5~\mathrm{kG}$), forming a distinct population of slowly rotating, weakly magnetic stars. In each mass bin this population first appears near the ZAMS age for that mass: $\sim$170--360~Myr for $0.3$--$0.5~M_{\odot}$, and $\sim$60--90 and $\sim$40--70~Myr for $0.7$--$0.9~M_{\odot}$ and $0.9$--$1.1~M_{\odot}$, respectively. Many of these stars are main-sequence field dwarfs placed at the ZAMS by our age procedure (Appendix~\ref{sec:logg_limits}), so these ages mark where each mass reaches the main sequence in the updated F16 models rather than a measured age at which the bifurcation develops. The pattern is consistent with rotation–activity coupling being established by the time stars reach the main sequence, and earlier in absolute age for higher-mass stars, as predicted by \citet{stuart_modelling_2025}. We develop this point further in Section~\ref{sec:rossby}.

\subsection{When Do Magnetism--Rotation Relations Emerge?}\label{sec:rossby}
Having established the age dependence of magnetic field strengths, we now ask when stellar rotation becomes the dominant regulator of magnetic field generation. On the main sequence (MS), magnetic activity and field strengths are primarily organized by the Rossby number, $Ro=P_{\rm rot}/\tau_c$, which combines stellar rotation with convective turnover time \citep[e.g.,][]{Noyes1984,wright_stellar-activity-rotation_2011,Reiners2022}. Determining when the $\langle B\rangle$--$Ro$ relation emerges during PMS evolution provides a direct observational test of the emergence of a rotation dependence in the stellar dynamo.

The Rossby number requires a convective turnover time, which is not directly observed. Turnover times from stellar models depend on the treatment of the convective envelope, change abruptly where stars become fully convective, and differ between evolutionary codes, while luminosity-based scalings calibrated on the main sequence \citep{Reiners2022} do not apply to PMS stars, which are overluminous for their mass. We therefore adopt the empirical main-sequence relation of \citet{Wright2018}, $\log_{10}(\tau_c/{\rm d})=2.33-1.50\,(M/M_\odot)+0.31\,(M/M_\odot)^2$, evaluated at the masses of Section~\ref{sec:hr} for every star. With this choice, $Ro$ compares the current rotation period of each star with the turnover time it will have on the main sequence, so that differences between age groups trace the evolution of the field and of the rotation period, not of a model-dependent $\tau_c$.

As the main-sequence reference we use the M dwarfs of \citet{Reiners2022}, whose fields were measured from CARMENES spectra with a different method, placed on the same scale from their masses and rotation periods. Following their procedure, we fit rapid rotators with an ordinary least-squares regression of $\log\langle B\rangle$ on $\log Ro$ and slow rotators with the ordinary least-squares bisector \citep{Isobe1990}, splitting the sample at their transition, which falls at $Ro=0.20$ on our scale. The resulting reference relations are $\langle B\rangle=1.84\,{\rm kG}\,Ro^{-0.15}$ for $Ro<0.20$ and $\langle B\rangle=0.31\,{\rm kG}\,Ro^{-1.28}$ for $Ro\geq0.20$. Where we need a strictly saturated subsample (Sections~\ref{sec:christensen} and \ref{sec:flores}), we use $Ro<0.1$. The slope of the slow branch agrees with their value of $-1.26\pm0.10$, and with their own turnover times the same procedure reproduces their published relation for rapid rotators, $2.05\,{\rm kG}\,Ro^{-0.11}$. 

\begin{figure*}
\centering
\includegraphics[width=1\linewidth]{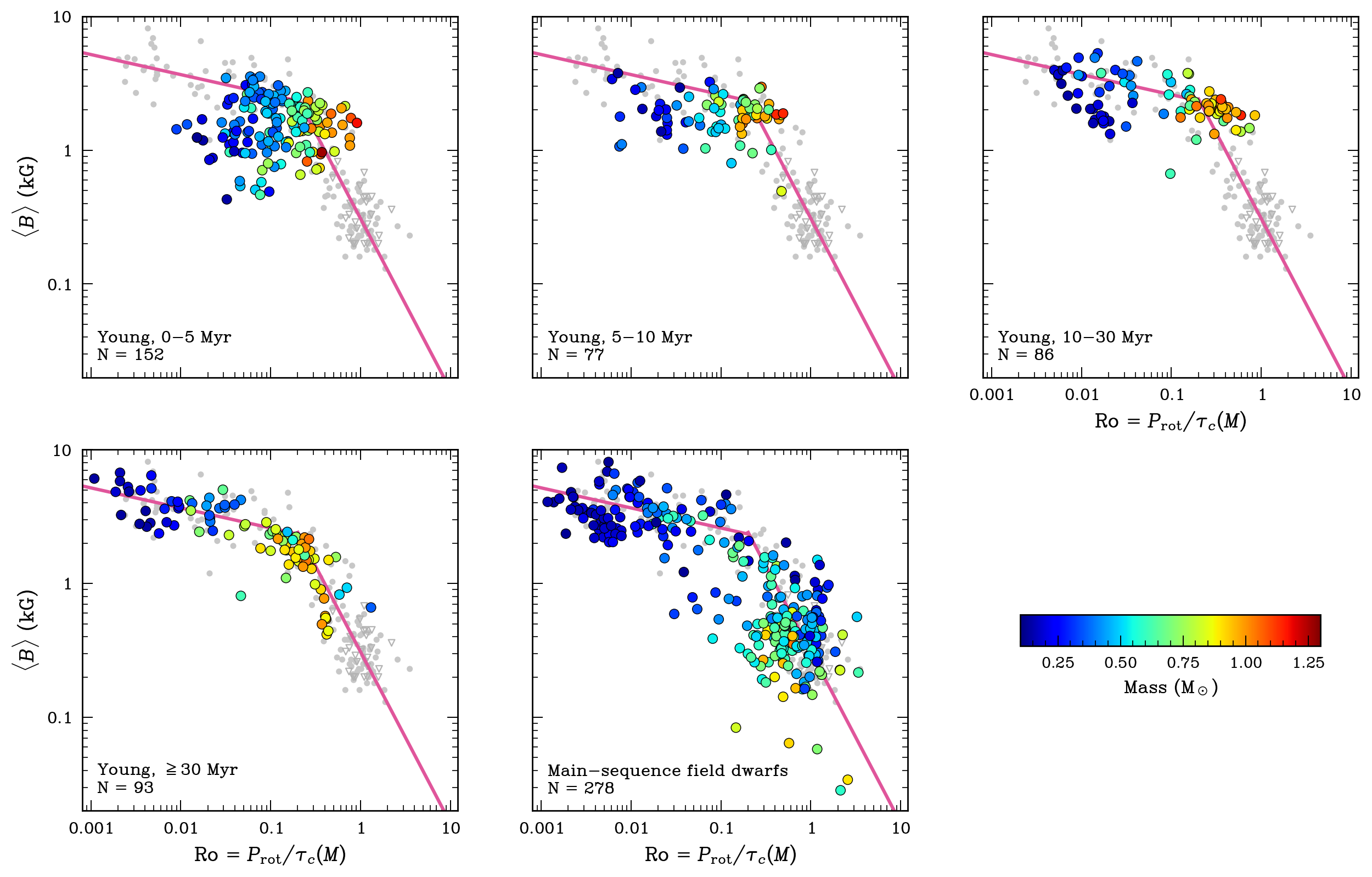}
\caption{\textbf{Magnetic field strength versus Rossby number for young stars in four age bins and for main-sequence field dwarfs.} Each panel shows $\langle B\rangle$ against $Ro=P_{\rm rot}/\tau_c(M)$, with $\tau_c$ from the main-sequence relation of \citet{Wright2018}, for young stars aged 0--5, 5--10, 10--30 and $\geq30$~Myr and for the main-sequence field dwarfs, whose ages are lower limits; the number of stars is given in each panel. Colored points are this work, colored by stellar mass. Gray points are the main-sequence M dwarfs of \citet{Reiners2022} on the same scale (open triangles: upper limits), and the pink lines are their relations for rapid and slow rotators, re-derived on this scale with their method.}\label{fig:B_ro_age}
\end{figure*}

Figure~\ref{fig:B_ro_age} presents the evolution of the magnetic field--Rossby number relation for young stars in four age bins and for the main-sequence field dwarfs. Below 10~Myr, $\langle B\rangle$ depends neither on the Rossby number, nor on stellar mass, nor on the size of the radiative core (Spearman $|\rho|\leq0.07$ and $p\geq0.26$ for each), with a median of $\sim$1.7~kG at all masses; including the young stars without periods, the  correlation with mass is $\rho=-0.10$ ($p=0.09$). At these ages, stars of different mass also have similar Rossby numbers. With turnover times that depend on both mass and age (Yale--Potsdam Stellar Isochrones, YAPSI; \citealt{Spada2017}), stars of $\geq0.7\,M_\odot$ have a median $\log Ro$ only 0.44~dex larger than stars of $<0.4\,M_\odot$. After 10~Myr the more massive stars move to larger Rossby numbers: the difference grows to 1.08~dex at 10--20~Myr, 1.30~dex at 20--30~Myr and 1.76~dex beyond 50~Myr (the 30--50~Myr bin has only one star below 0.4~$M_\odot$), close to the 1.66~dex of the field dwarfs. Higher-mass stars therefore move to larger Rossby numbers and reach the unsaturated regime first, both because they rotate more slowly than lower-mass stars of the same age (the correlation between mass and $\log P_{\rm rot}$ grows from 0.26 below 10~Myr to 0.57 at 10--20~Myr) and because the development of their radiative cores shortens $\tau_c$. On the scale of Figure~\ref{fig:B_ro_age}, where $\tau_c$ depends on mass alone, part of this gradient is present at all ages, but it also widens after 10~Myr, from 0.86 to 1.34~dex.

How closely the young stars follow the main-sequence relation depends on both their age and their mass. Younger than 10~Myr, most stars are saturated ($Ro<0.2$), and their median field of 1.73~kG is little more than half the 3.07~kG of the saturated field dwarfs. This difference disappears first in the most massive stars: saturated stars of $\geq0.6\,M_\odot$ agree with the relation by 5--10~Myr, those of 0.35--0.6~$M_\odot$ by 10--30~Myr, and the fully convective stars below 0.35~$M_\odot$ only after 30~Myr. The unsaturated young stars, nearly all of them of $\geq0.6\,M_\odot$, have stronger fields than main-sequence stars at the same Rossby number until $\sim$30~Myr. Beyond 30~Myr, saturated and unsaturated stars of all masses follow the relation as closely as the field dwarfs do. The saturated stars show the same convergence with age when $\tau_c$ is taken from YAPSI at each star's own mass and age. Field measurements are hardest at the youngest ages, and young stars vary by up to $\sim$1~kG on rotational and secular timescales \citep{Myself_rotation}. This variability widens the distribution of fields but does not shift its median, so it cannot account for the difference younger than 10~Myr.

This evolutionary sequence is consistent with both empirical and theoretical studies. For instance, \citet{argiroffi_supersaturation_2016} detected the emergence of an unsaturated regime in X-ray luminosity for stars with $M \geq 1.2\ M_{\odot}$ by 14~Myr in h~Per, with no evidence of such a transition for lower-mass stars. This is consistent with our finding that the higher-mass stars of our sample begin to move toward the unsaturated regime by $\sim$10–20~Myr. Recent modeling by \cite{stuart_modelling_2025}, combining the X-ray luminosity relations of \cite{Getman2023} with the stellar evolution tracks of \cite{amard_first_2019}, further predicts that the highest-mass stars ($\sim$1.5 $M_{\odot}$) should enter the unsaturated regime by $\sim$15~Myr.

The rapid rotators among the field dwarfs  have nearly twice the median field of the youngest rapid rotators (3.07 against 1.73~kG). Because the Rossby number does not predict the field strength at ages $\lesssim10$~Myr, this increase is unlikely to be driven by rotation and instead appears to reflect the structural evolution of the star. It is consistent with the energy-flux dynamo scaling of \citet{Christensen2009Nature}, in which the saturated field strength is set by the available convective power and mean density rather than by rotation. We test this scaling in Section~\ref{sec:christensen}.

Taken together, these results reinforce that the canonical Rossby-number dependence of stellar magnetism is not present at the youngest ages. Rapidly rotating stars reach the main-sequence relation by 5--10~Myr above 0.6~$M_\odot$ and only after 30~Myr below 0.35~$M_\odot$, slowly rotating stars by the time they reach the main sequence, and young stars older than 30~Myr and the field dwarfs follow the relation established for main-sequence M dwarfs.

\section{Discussion}\label{sec:discussion}
Our measurements describe a consistent sequence of magnetic evolution from the youngest stars through the ZAMS. Surface magnetic field strengths increase during the PMS, reaching characteristic saturated values of a few kilogauss by the time stars reach the main sequence, while the familiar dependence of stellar magnetism on Rossby number emerges only gradually over the same interval. In this section, we discuss the implications of this evolutionary sequence for stellar dynamo theory, magnetic stellar evolution models, and the environments of young planetary systems.

\subsection{Structure and Rotation as Regulators of the Field}
\citet{gregory_can_2012} argued that the growth of a radiative core changes the magnetic fields of PMS stars: fully convective stars tend to host simple, strong large-scale fields, and stars with substantial radiative cores increasingly complex ones. Our measurements extend this picture from the large-scale topology to the total field strength. Younger than $\sim$10~Myr, $\langle B\rangle$ depends neither on Rossby number nor on mass or radiative-core size, whereas stars at or near the main sequence follow the saturated and unsaturated branches of the main-sequence relation. Early in the PMS the field therefore follows the structural evolution of the star (contraction, the growth of the radiative core and the thinning of the convective envelope), which also changes $\tau_c$ and thus the Rossby number at a fixed rotation period.

The energy-flux scaling of \citet{Christensen2009Nature} offers a physical basis for this behavior. In their simulations of rapidly rotating convective dynamos, the magnetic energy density is set by the convective power rather than by the rotation rate, $B\propto\rho^{1/6}F_{\rm conv}^{1/3}$, where $\rho$ is a representative density of the dynamo region and $F_{\rm conv}$ the convective energy flux. Rotation must be fast enough to organize the flow, but beyond that, faster rotation does not strengthen the field. Our youngest stars, with low Rossby numbers, would then be saturated dynamos whose fields change as contraction alters $\rho$ and $F_{\rm conv}$. The rise of $\langle B\rangle$ over the first tens of Myr would reflect a changing convective-power ceiling rather than rotational amplification, and rotation would become an observable regulator only once stars reach the unsaturated regime. We test the scaling in Section~\ref{sec:christensen}.

Studies of magnetic activity point the same way. The youngest PMS populations show weak or no rotation--activity relations \citep{Getman2023}, in h~Per the unsaturated regime appears first among the more massive stars \citep{argiroffi_supersaturation_2016}, and evolutionary models predict that the unsaturated $L_X$--Rossby relation sets in first at high mass and progressively later at lower masses \citep{stuart_modelling_2025}. From ZDI maps of solar-type stars aged 20--250~Myr, \citet{Folsom2016} likewise found that the large-scale field follows structural changes during the PMS and rotational evolution on the main sequence. Models that tie the PMS field to rotation alone are therefore incomplete: stellar structure sets the field strength during the first tens of Myr, and rotation takes over only after the stars have contracted substantially.

\subsection{Testing the Energy-Flux Scaling}\label{sec:christensen}
The scaling of \citet{Christensen2009Nature} makes a quantitative prediction for the saturated stars: if their field is set by the convective energy flux, it should grow as the stars contract. We test it in the form applied to low-mass stars by \mbox{\citet{Reiners2009BD}} and \citet{reiners_magnetic_2010}, $\langle B\rangle=C\,\rho^{1/6}q^{1/3}$, with $\rho$ the mean density and $q=\sigma T_{\rm eff}^4$ the bolometric flux, taking the radius and luminosity of each star from the updated F16 magnetic models at its mass and age. The constant $C$ is the only free parameter, and its reference value is fixed on the saturated ($Ro<0.1$) M dwarfs of \citet{Reiners2022}. The scaling describes the field in the dynamo region, however, and the factor relating it to the surface-averaged $\langle B\rangle$ need not be the same at all masses, in particular once a radiative core forms. We therefore fit one constant $C(M)$ per 0.1~$M_\odot$ interval to the pre-ZAMS stars, so that the shape of each predicted curve with age is that of the scaling alone.

\begin{figure*}
\centering
\includegraphics[width=\linewidth,height=0.8\textheight,keepaspectratio]{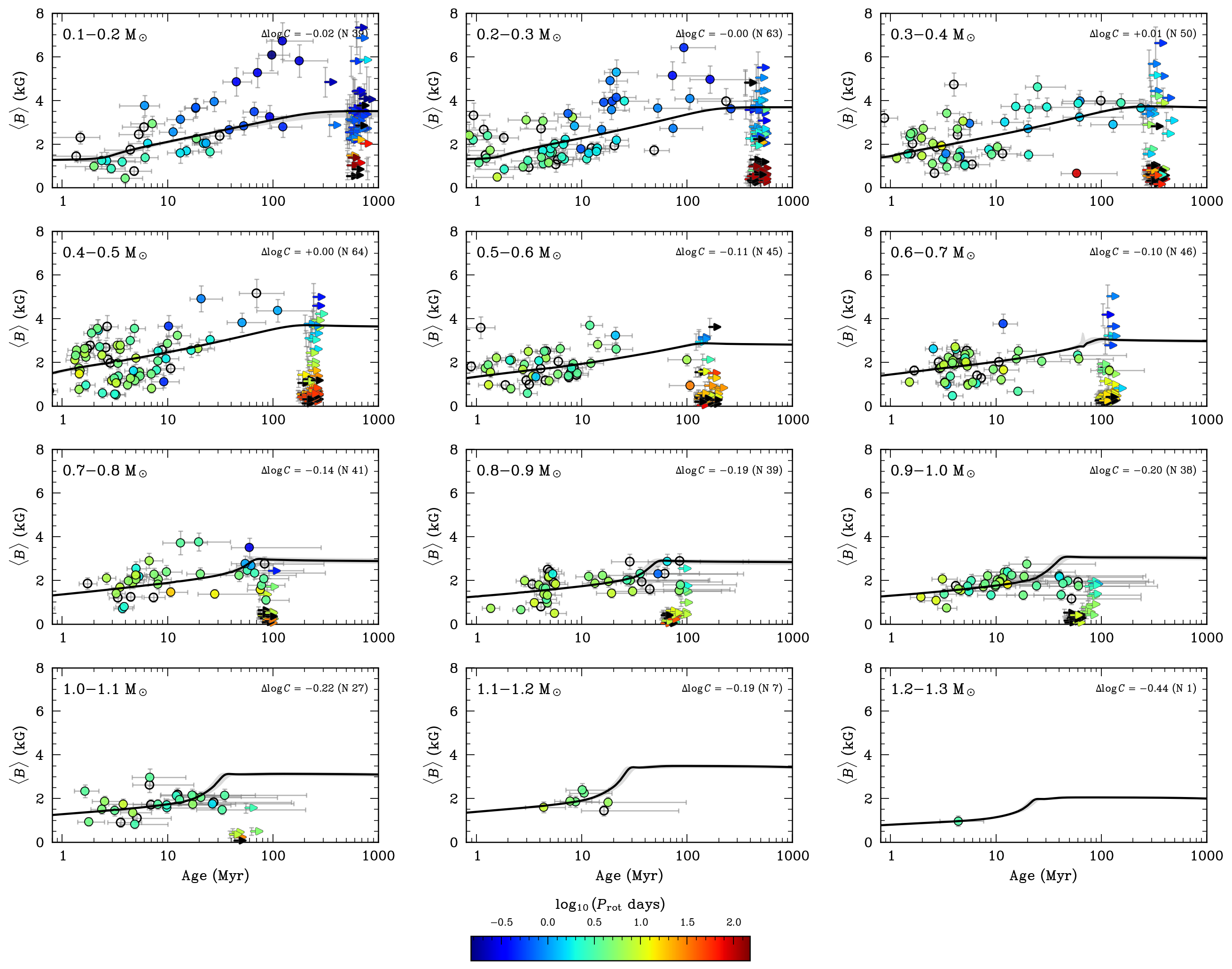}
\caption{\textbf{Mean field against age compared with the energy-flux scaling, in 0.1~$M_\odot$ mass intervals.} Symbols as in Figure~\ref{fig:mag_hr_2}. The black curve is the prediction $\langle B\rangle=C(M)\,\rho^{1/6}(\sigma T_{\rm eff}^4)^{1/3}$ along the updated F16 magnetic model at the central mass of each interval, and the gray band spans the interval's edge masses. $\Delta\log C$ is the offset of the constant, fitted to the pre-ZAMS stars (circles), from the value fixed on the saturated M dwarfs of \citet{Reiners2022}; $N$ is the number of stars in the fit.}\label{fig:christensen}
\end{figure*}

Figure~\ref{fig:christensen} shows the prediction along the models for each interval, in the format of Figure~\ref{fig:mag_hr_2}. Below 0.5~$M_\odot$, which contains most of the saturated M dwarfs of \citet{Reiners2022} (median mass 0.29~$M_\odot$), $C(M)$ equals their value to within 0.02~dex. Where our young stars overlap in mass with the main-sequence calibration sample, the normalization fixed on that sample therefore reproduces their fields without any adjustment, so the agreement is an independent test of the scaling rather than a fit. At 0.5--1.2~$M_\odot$ the constant is 0.10--0.22~dex lower. With this constant the scaling follows the rise of the field in every mass interval: the median residuals of the pre-ZAMS stars younger and older than 10~Myr are between $-0.08$ and $+0.09$~dex. The contraction of the star, through its increasing density, therefore accounts for most of the rise of the saturated field, without any explicit dependence on rotation. The main departure is a group of the fastest rotators at 0.1--0.2~$M_\odot$, which reach 5--8~kG after $\sim$10~Myr, above the prediction. Stars outside the strictly saturated subsample ($Ro\geq0.1$) fall below the prediction, increasingly so at larger $Ro$, as expected once rotation rather than the available convective energy limits the dynamo. We examine this rotation dependence in a forthcoming paper.

\subsection{Implications for Magnetic Stellar Evolution Models}
Magnetic stellar evolution models have demonstrated that magnetic fields can substantially alter the inferred properties of PMS stars by inhibiting convection, inflating stellar radii, lowering effective temperatures, and modifying the timescale of contraction toward the main sequence \citep[e.g.,][]{Feiden2012model,Feiden2016,Somers2015,Somers2020}. In most such calculations, however, the magnetic field strength or the efficiency of magnetic inhibition is treated as an imposed parameter rather than as an evolving quantity constrained directly by observations. These models therefore compute how a star evolves in the presence of a specified magnetic field, but do not generally predict how the field itself changes as the stellar structure and rotation evolve.

In the F16 models, the magnetic field strength is determined through a surface boundary condition that requires the surface magnetic pressure to be in equipartition with the gas pressure in the stellar atmosphere (tuned at 10~Myr in the 2016 models and updated at every time step in the updated version we use), together with an assumed radial profile, $B(r)$, through the stellar interior. This prescription has several limitations. First, magnetic field measurements of young stars frequently exceed the nominal photospheric equipartition value \citep[e.g.,][]{Safier1999,johnskrull_magnetic_2007}. Such super-equipartition measurements can be understood if the observed flux is concentrated into strong, localized magnetic regions such as starspots \citep{Shulyak2014,PerezPaolino2025separating}, rather than distributed uniformly across the stellar surface.

A more significant concern is that the equipartition prescription, in both versions, allows magnetic effects to persist well onto the main sequence because the imposed surface field depends primarily on the atmospheric gas pressure, and therefore on surface gravity and opacity, rather than on the observed evolution of stellar magnetism or rotation. Applied to a solar-mass MS star, this prescription would imply surface fields of order $\sim0.5$--$1.0$~kG, substantially larger than the characteristic disk-integrated field of the present-day Sun. Continued magnetic inflation of main-sequence models would place their ZAMS at lower surface gravities than those of old main-sequence M~dwarfs \citep[e.g.,][]{Shulyak2019}. The degree of radius inflation and temperature suppression depends on how magnetic fields inhibit convective transport, so the structural impact of magnetism should itself evolve as the field changes. A star may experience increasing magnetic inhibition during early contraction, followed by magnetic effects of a scale set by rotation. Models that assume a constant magnetic efficiency may therefore introduce mass- and age-dependent biases in inferred stellar properties.

A related limitation applies to the SPOTS models \citep{Somers2020}. These calculations adopt a fixed spot-to-photosphere temperature ratio of $T_{\rm spot}/T_{\rm phot}=0.8$ and compute separate evolutionary sequences at prescribed spot filling factors, with each value of $f_{\rm spot}$ retained throughout the full evolution of the model. Increasing the assumed spot coverage shifts the tracks toward lower effective temperatures, larger radii, and moderately lower surface gravities while these structural differences persist until the stars reach the main sequence. This treatment is useful for isolating the structural consequences of a specified spot morphology, but is unlikely to represent the true temporal evolution of magnetic surface structure. Observations suggest that spot filling factors depend on both rotation rate \citep{Cao2022,Cao2025} and age \citep{Morris2020}, while the spot temperature contrast varies systematically with stellar effective temperature \citep{Berdyugina2005,PerezPaolino2025b}. If spot coverage declines as stars approach the ZAMS, fixed-$f_{\rm spot}$ tracks would retain excessive radius inflation and consequently predict ZAMS surface gravities that are systematically too low.

\subsection{Class~I/Flat-Spectrum versus Class~II/III Sources}
\citet{flores_ishell_2024} measured surface magnetic fields for 42 Class I/flat-spectrum sources and compared them to a sample of 39 Class II/III stars \citep{Flores2022}. They found no statistically significant difference between the distributions of magnetic field strengths. 

This null result is expected, because the Class I/II/III classification is observational, reflecting the circumstellar environment rather than the internal structure of the star \citep{Lada1987}. Most of the stars in the \citet{flores_ishell_2024} sample remain fully convective and occupy a relatively narrow range of internal evolutionary states. In contrast, our sample spans the onset of radiative core formation, substantial contraction toward the main sequence, and the associated changes in convective turnover time and rotation. We therefore do not expect strong magnetic evolution across the Class I–III sequence alone, but rather across the structural transitions that occur later during pre-main-sequence evolution.
\subsection{Comparison with iSHELL Measurements of Young Stars}\label{sec:flores}
\begin{figure*}[!htb]
\centering
\includegraphics[width=0.9\linewidth]{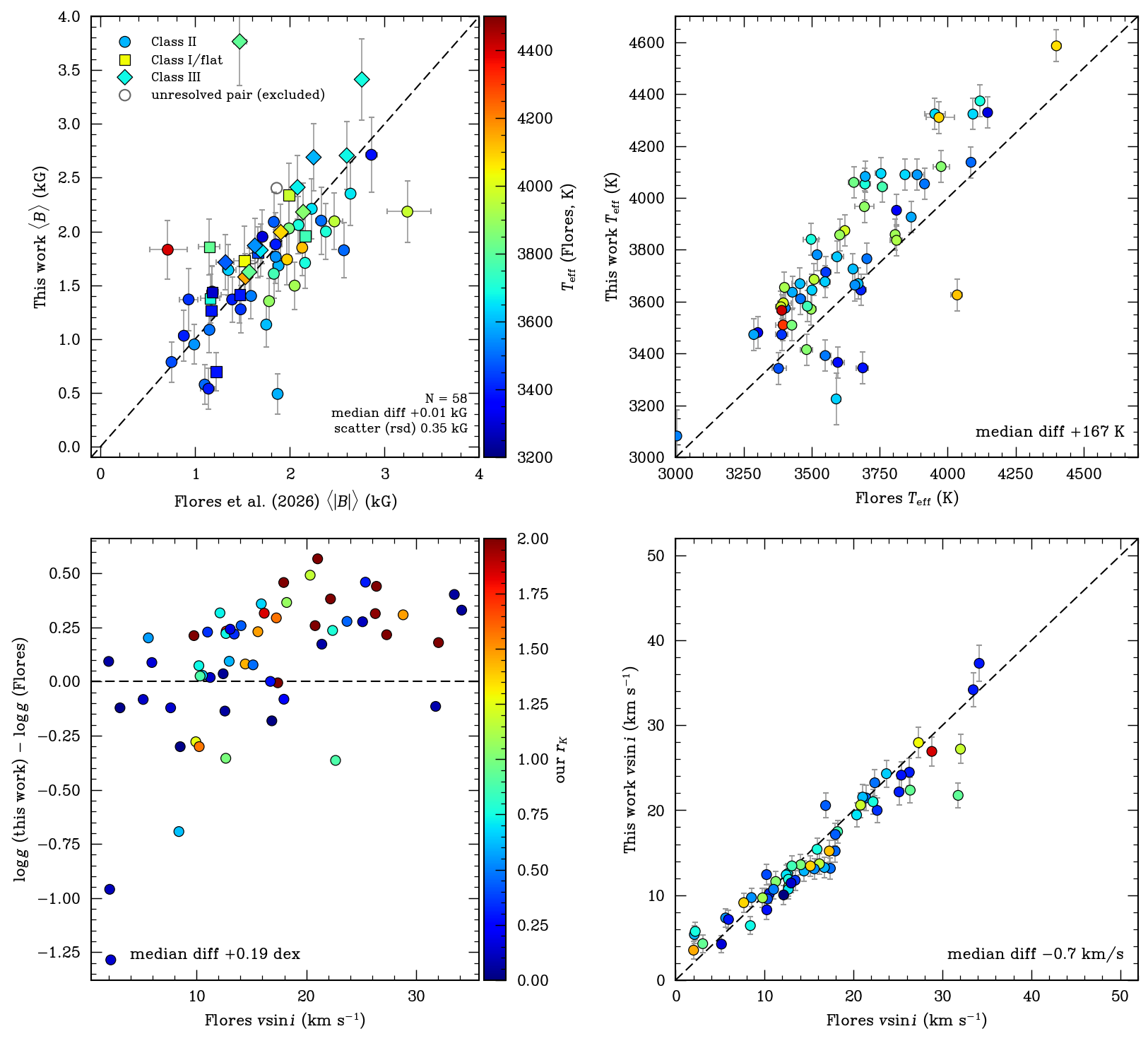}
\caption{\textbf{Comparison with \citet{Flores2026} for the 58 stars in common.} Top left: Our $\langle B\rangle$ against their $\langle|B|\rangle$, colored by their $T_{\rm eff}$; symbols mark the evolutionary class. The open circle is an unresolved pair that we exclude. Their uncertainties are converted from $3\sigma$ to $1\sigma$. Top right: $T_{\rm eff}$. Bottom left: Difference in $\log g$ against their $v\sin i$, colored by our $K$-band veiling. Bottom right: $v\sin i$. Dashed lines mark equality.}\label{fig:flores}
\end{figure*}

\citet{Flores2026} measured mean surface field strengths for 109 young stars from $K$-band iSHELL spectra ($R\approx50{,}000$) with MOOGSTOKES and MARCS models: 37 stars in TW~Hya, $\beta$~Pic/32~Ori, the Pleiades and AB~Dor, and 72 Class~I/flat-spectrum and Class~II stars from their earlier work \citep{Flores2022,flores_ishell_2024}. Sixty-nine of their stars have a counterpart in our sample. Excluding five whose component identification is uncertain or differs between the two studies (e.g., IRAS~04113+2758), one for which they report an upper limit (SR~24A) and five whose fits are not in our analyzed sample, 58 stars have field measurements from both studies (36 Class~II, 10 Class~I/flat-spectrum and 12 Class~III). Our $\langle B\rangle$ and their $\langle|B|\rangle$ agree in the median: the median difference (this work minus theirs) is $+0.01$\,kG, the robust scatter is 0.35\,kG, the median ratio is 1.00, and the Pearson correlation coefficient is 0.62. For 79\% of these stars the two values agree within $2\sigma$ of the combined uncertainties. Their model has a single field covering the visible surface, which returns a value between $\langle B\rangle$ and the root-mean-square field (Section~\ref{sec:singlecomp}). For the 58 stars in common, a single-field fit to our spectra gives fields higher than our $\langle B\rangle$ by a median of 0.21\,kG (16--84\%: 0.01--0.33\,kG; 52 of the 58 stars), and by up to 0.49\,kG (DK~Tau~A). Their single-field values therefore agree with our multi-component $\langle B\rangle$ in the median but lie about 0.2~kG below single-field fits to our spectra; the analyses also differ in the spectral range, the treatment of veiling and the synthetic spectra (Figure~\ref{fig:flores}), and how much each of these contributes requires further investigation. Their synthetic spectra were computed with MOOGSTOKES.  In the MOOGSTOKES grids we tested (Appendix~\ref{sec:moogstokes}), the atomic-line populations make the $K$-band Ti~\textsc{i} lines 10--11\% stronger at 3300~K than molecular-equilibrium populations. We have not reproduced their line selection and fitting, so we do not know whether or how much this affects their fields. The median difference is $-0.19$\,kG for the Class~II stars, $+0.18$\,kG for the Class~I/flat-spectrum sources, $+0.19$\,kG for the Class~III stars and $+0.28$\,kG for the TW~Hya members. The difference does not depend significantly on $T_{\rm eff}$ or $v\sin i$ (Spearman $|\rho|\leq0.09$, $p\geq0.50$), and it decreases weakly with $K$-band veiling ($\rho=-0.29$, $p=0.03$). Twelve stars differ by more than 0.5\,kG, four of them higher in our fits (most, by 2.3\,kG, HIP~16563~SE) and eight lower (most, by 1.4\,kG, GSS~37~W). The projected rotational velocities agree to $-0.7$\,km\,s$^{-1}$ (robust scatter 1.8\,km\,s$^{-1}$). Our $T_{\rm eff}$ values are higher than theirs by a median of 167\,K (robust scatter 130\,K). Offsets of this size can arise from the different wavelength coverage and from differences in the line data, molecular opacities and atomic populations of the synthetic spectra (Appendix~\ref{sec:moogstokes}). Our surface gravities are higher than theirs by a median of 0.19\,dex, and the difference grows with $v\sin i$ (Spearman $\rho=0.58$; Figure~\ref{fig:flores}); for the 11 association members in common, our gravities lie a median of 0.09\,dex below the isochrones of the group ages in the updated F16 magnetic models, with a robust scatter of 0.15\,dex.

\begin{figure*}[!hbt]
\centering
\includegraphics[width=\linewidth]{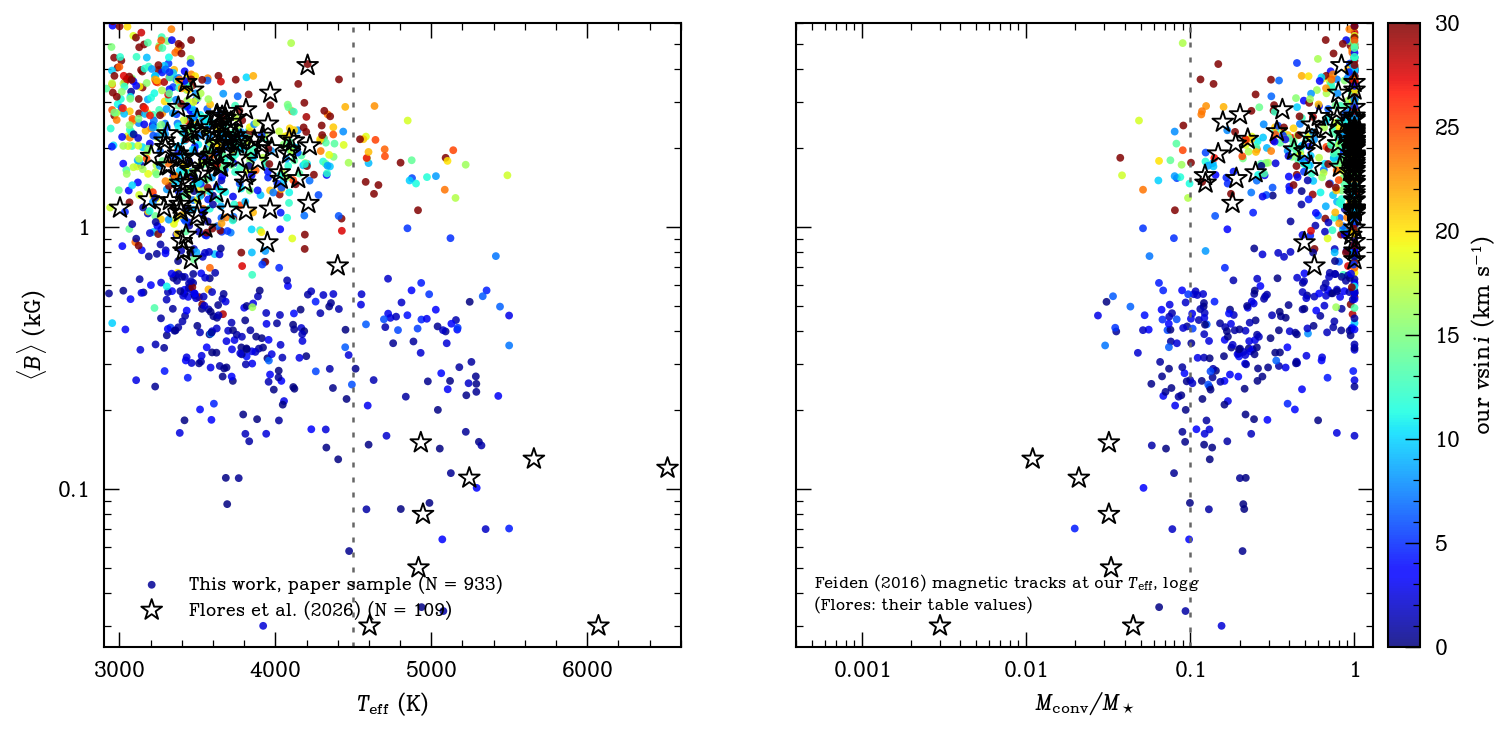}
\caption{\textbf{Field strength against $T_{\rm eff}$ (left) and the convective-envelope mass fraction (right).} Dots: the 933 stars of this work, colored by $v\sin i$; $M_{\rm conv}/M_\star$ is interpolated in the magnetic models of \citet{Feiden2016} at our $T_{\rm eff}$ and $\log g$. Stars: the 109 stars of \citet{Flores2026}, with their tabulated values. Dotted lines mark 4500~K and $M_{\rm conv}/M_\star=0.1$.}\label{fig:flores_claims}
\end{figure*}

\citet{Flores2026} report that all their stars cooler than $\sim$4500\,K have $\langle|B|\rangle\gtrsim0.7$\,kG, whereas their eight stars hotter than $\sim$4500\,K, all with $M_{\rm conv}/M_\star<0.1$, have fields below 0.2\,kG, and they conclude that the field weakens as the convective envelope thins. Their association sample extends $K$-band field measurements of young stars to the age of the Pleiades, and our data lead us to a different interpretation. In their sample, envelope depth and age vary together: all eight warm stars are Pleiades or AB~Dor members (112--130~Myr), and none of their stars younger than 30~Myr has $M_{\rm conv}/M_\star<0.1$, so their weak- and strong-field stars also differ in age and rotational history. Their sample also has no stars between these two groups: none of their stars has $M_{\rm conv}/M_\star$ between 0.05 and 0.1, and only two lie between 4300 and 4700~K (Figure~\ref{fig:flores_claims}). Our sample has 69 stars with $M_{\rm conv}/M_\star=0.05$--0.1 and 63 between 4300 and 4700~K, and their fields fill the range between the two groups (0.1--1.7\,kG and 0.2--2.4\,kG between the 10th and 90th percentiles), with no step at 4500~K or at $M_{\rm conv}/M_\star=0.1$. Our sample also contains 70 stars younger than 30~Myr whose radiative cores hold 40--90\% of the mass (median $\langle B\rangle=1.95$\,kG).

Most of their warm weak-field stars, however, are not slow rotators. Five of the eight have $v\sin i=11$--20\,km\,s$^{-1}$, which, because $\sin i\leq1$, at their masses and ages limits their periods to less than 3.5~d and their Rossby numbers to less than 0.13--0.28 \citep[with the turnover times of][]{Wright2018}, close to saturation. In our sample, every star above 4500\,K with $v\sin i\geq10$\,km\,s$^{-1}$ has $\langle B\rangle\geq1$\,kG (see below). The weak fields of these stars therefore differ from our measurements of comparable stars, and the two samples have no warm stars in common to locate the difference. 

They also find that kilogauss fields persist in stars with radiative cores. In our sample the internal structure affects the field through the Rossby number. We estimated $M_{\rm conv}/M_\star$ for our stars from the magnetic models of \citet{Feiden2016} at our $T_{\rm eff}$ and $\log g$ (for stars below the ZAMS, at the ZAMS gravity for their $T_{\rm eff}$; the updated models do not list convective-envelope masses). Of the 635 stars with radiative cores, 350 (55\%) have $\langle B\rangle\geq1$\,kG (their sample: 33 of 44; Figure~\ref{fig:flores_claims}), but whether a star with a radiative core keeps a kilogauss field depends on its rotation: 88\% of those with $Ro<0.1$ have $\langle B\rangle\geq1$\,kG (median 2.88\,kG), 69\% of those with $0.1\leq Ro<0.5$ (median 1.63\,kG) and 15\% of those with $Ro\geq0.5$ (median 0.45\,kG). The stars with radiative cores are mostly those that have left the saturated regime: the fraction of our stars with $Ro\geq0.2$ rises from 9\% for fully convective stars to 47\% for cores holding 10--30\% of the mass and 73\% for cores holding 60--90\% (Spearman $\rho=0.62$ between core fraction and $\log Ro$, for young stars as for the whole sample). The weaker fields of these stars largely reflect this transition to the unsaturated regime. Among saturated stars the field strength does not depend on the size of the core. Stars with $Ro<0.1$ have a median field of 2.66\,kG when fully convective and 2.78\,kG when the radiative core holds more than 60\% of the mass (Spearman $\rho=+0.03$ for 303 stars), and the weak fields occur among the slow rotators, which make up most of the stars with large cores. At larger Rossby numbers, however, the field decreases with the core fraction ($\rho=-0.40$ for 283 stars with $0.1\leq Ro<0.5$ and $-0.49$ for 120 stars with $Ro\geq0.5$), and a partial rank correlation that controls for $\log Ro$ and mass gives $-0.21$ for the whole sample. This dependence comes from the main-sequence field dwarfs ($-0.58$ and $-0.49$ in the two $Ro$ ranges, partial $-0.35$); among young stars it is absent ($-0.05$ and $+0.19$, partial $+0.10$). The same holds for the warmest stars and the thinnest envelopes. Of the 26 stars hotter than 4500\,K with $v\sin i\geq10$\,km\,s$^{-1}$, all have $\langle B\rangle\geq1$\,kG (median 1.81\,kG), against a median of 0.38\,kG for the 76 slower rotators, and the 15 stars with $v\sin i\geq10$\,km\,s$^{-1}$ and $M_{\rm conv}/M_\star<0.1$ all have $\langle B\rangle\geq1$\,kG (median 1.78\,kG; median of the 64 slower ones: 0.38\,kG). Sixteen of our 102 stars above 4500\,K have $\langle B\rangle<0.2$\,kG, all of them slow rotators. This does not mean that rotation alone sets the field, however. Among stars younger than 10~Myr, $\langle B\rangle$ correlates neither with the Rossby number nor with the core fraction, and among young saturated stars ($Ro<0.1$) the median field rises from 1.4~kG at 0--5~Myr to 1.8, 3.0 and 3.7~kG at 5--10, 10--30 and $\geq30$~Myr as the stars contract. The stellar structure sets this saturated field strength, as the energy-flux scaling reproduces (Section~\ref{sec:christensen}), while the radiative core matters because it accompanies the move into the unsaturated regime, where rotation regulates the field; among saturated stars, and among young stars at a given Rossby number, neither the persistence of kilogauss fields nor the weak fields of stars with thin envelopes seems to depend on the envelope depth. In our sample the weak fields of stars with thin envelopes occur among slow rotators, whereas most of the weak-field stars of \citet{Flores2026} rotate fast enough to be near saturation; measuring the same warm stars with both methods would show whether the difference lies in the stars or in the analyses. Our data therefore do not support the conclusion that the field weakens as the convective envelope thins. The envelope depth enters through the rotational evolution, which sets the Rossby number, and through the energy flux, which sets the saturated field strength (Section~\ref{sec:christensen}); among young stars at a given Rossby number, the size of the radiative core has little effect on $\langle B\rangle$.

\subsection{Radiative Cores and Field Topology}\label{sec:topology}
Among saturated stars, the size of the radiative core does not change $\langle B\rangle$ (Section~\ref{sec:flores}): stars with $Ro<0.1$ have median fields of 2.66~kG when fully convective and 2.78~kG when the core holds more than 60\% of the mass. If the core affects the dynamo, the effect must therefore lie mainly in how the field is organized rather than in its total strength. Spectropolarimetry shows such a change. From ZDI maps of T~Tauri stars, \citet{gregory_can_2012} proposed that fully convective stars and those with small radiative cores host strong, largely axisymmetric fields dominated by a dipole, whereas stars with substantial cores host weaker dipoles within complex, non-axisymmetric fields. Main-sequence M dwarfs show the same contrast across the fully convective boundary \citep{Morin2008}, and \citet{See2025} find that fully and partially convective M dwarfs differ mainly in their large-scale topology.

The two results are compatible because the two techniques measure different parts of the field. Zeeman broadening in Stokes~$I$ responds to the unsigned field in the line-forming layers on all spatial scales and depends little on its orientation, so $\langle B\rangle$ is dominated by small-scale flux. ZDI recovers only the coherent large-scale component, which in young active stars is a small fraction of the total field \citep{Kochukhov2020,See2020}. A transfer of flux from large to small scales, or from a dipole to higher-order multipoles, can therefore change a ZDI map substantially while leaving $\langle B\rangle$ nearly unchanged.

Dynamo simulations point to the tachocline as the cause of this reorganization. Simulations of fully convective M dwarfs and of M dwarfs with a tachocline differ more in the symmetry, coherence and dipolar fraction of the field than in its overall amplitude \citep{browning_simulations_2008,Bice2023}. The tachocline adds a layer of strong rotational shear in which toroidal flux can be generated and stored, and only the part of that flux that rises through the convective envelope reaches the photosphere. The growth of the core would then change where the field is generated and how it emerges, rather than the convective power that sets its strength (Section~\ref{sec:christensen}). This picture predicts that, at fixed Rossby number, the ratio of the large-scale ZDI field to $\langle B\rangle$ decreases as the radiative core grows, which can be tested on stars with both measurements.

\subsection{Revisiting the High-Energy Evolution of Young Planetary Systems}
Simulations and observations indicate that stellar high-energy emission depends strongly on magnetic flux, with relations of the form $L_X,L_{\mathrm{EUV}}\propto\Phi_B^n$ and inferred exponents typically in the range $n\sim2$--$4$ \citep{Zhuleku2021,Brun2017,Basri2021}, although the relation of \citet{Pevtsov03_relationship_between} for solar and stellar active regions is nearly linear. Because the unsigned magnetic flux scales as $\Phi_B\propto R_\star^2\langle B\rangle$, the rise of $\langle B\rangle$ during the PMS, and the weaker fields of main-sequence slow rotators, should be reflected in the high-energy irradiation history. An increase in $\langle B\rangle$ by a factor of two would double the magnetic flux at fixed radius and could increase the high-energy luminosity by approximately $0.6$--$1.2$~dex for $n=2$--$4$. During PMS contraction, however, $R_\star^2$ falls as well, so the total flux $\Phi_B$ will depend on the specific mass and spin of a given star.

This may explain the unusual X-ray evolution observed in young stars. \citet{Getman2022} found that X-ray luminosity initially increases and subsequently declines during the first $\sim10$--$20$~Myr for stars with $M_\star\lesssim1.5\,M_\odot$, rather than decreasing monotonically from the youngest ages. The magnetic evolution measured in our sample is consistent with the early rise: surface fields strengthen during the PMS at a mass-dependent rate, and main-sequence stars, especially the slow rotators, have weaker fields once they enter the unsaturated Rossby regime. The early rise in X-ray emission may therefore reflect the increasing surface field strength during PMS structural evolution, while the subsequent decline may mark the onset of rotationally regulated magnetic weakening. Consistent with this interpretation, \citet{Getman2022} found offsets of up to $\sim0.5$~dex between observed X-ray luminosities and the rotation-based evolutionary prescriptions of \citet{Johnstone2021} for $0.75$--$1.0\,M_\odot$ stars younger than $\sim10$~Myr. Offsets of this magnitude are consistent with the magnetic-field evolution inferred here.

These results also bear on the atmospheric evolution of young planets. High-energy photons heat and ionize the upper atmospheres, driving hydrodynamic escape and influencing the lifetimes of primordial envelopes, the evolution of planetary radii, and the long-term retention of volatile material \citep{airapetian_how_2017}. Existing atmospheric-loss calculations commonly prescribe stellar X-ray and EUV histories using simplified age- or rotation-based relations \citep[e.g.,][]{Johnstone2021}. Such prescriptions generally assume either an initially saturated luminosity followed by monotonic decay or a universal transition tied to rotation. Our results indicate that this approach may be incomplete during the PMS, because the surface field that powers high-energy emission evolves in a mass-dependent manner, rising during the PMS, before the mature rotation--activity relation becomes established.

Atmospheric escape is most efficient during the first tens to hundreds of Myr, when planets remain inflated and their host stars are highly active. Recent calculations further suggest that quiescent high-energy irradiation, rather than rare flares alone, dominates the integrated atmospheric mass loss over planetary lifetimes \citep{caldiroli_why_2025}. Surface fields that keep strengthening during the PMS could therefore expose young planets to stronger sustained irradiation than predicted by monotonic activity-decay models. Because the age of peak magnetic field strength depends on stellar mass, planets orbiting stars of different masses may experience qualitatively different irradiation and mass-loss histories even when their present-day stellar properties are similar.

\section{Conclusion}\label{sec:conclusion}

In this work, we assembled the largest homogeneous sample of magnetic field measurements to date, comprising 499 young stars spanning $0.1$--$1.3~M_\odot$ and ages from $\lesssim1$~Myr to the ZAMS, together with a main-sequence reference sample of 409 field dwarfs. Using high-resolution IGRINS spectra and magnetized radiative-transfer models, we traced the evolution of the surface-averaged magnetic field, $\langle B\rangle$, as a function of stellar mass, age, structure, and rotation. Our principal findings are as follows:

\begin{enumerate}
    \item At fixed mass, magnetic fields strengthen during the PMS, from characteristic values of order $\sim1$~kG to $\sim2$--$4$~kG at a mass-dependent age. Stars at or near the main sequence, many of them field dwarfs, mostly of unknown age, have weaker fields, especially the slow rotators. Because our ages are lower limits at and beyond the ZAMS, this decline compares PMS and main-sequence stars and is not a resolved age sequence.

    \item The age at which magnetic fields peak depends strongly on stellar mass, with higher-mass stars reaching their maximum field strengths earlier than lower-mass stars. This suggests that the evolution of stellar structure is the dominant regulator of magnetic field strengths during the earliest PMS phases.

    \item Among stars younger than $\sim10$~Myr, magnetic field strength shows no statistically significant dependence on Rossby number, stellar mass or the size of the radiative core; after 10~Myr, higher-mass stars move to larger Rossby numbers and reach the unsaturated regime first. Therefore, rotation does not appear to be the primary organizing parameter at the youngest ages.

    \item The familiar saturated and unsaturated magnetism--Rossby relation emerges gradually and in a mass-dependent fashion between $\sim10$ and 30~Myr. Young stars older than 30~Myr and the main-sequence field dwarfs follow the relation of main-sequence M dwarfs \citep{Reiners2022}, with median offsets between $-0.13$ and $-0.03$~dex.

    \item The rise of the field of rapid rotators ($Ro<0.1$) follows the energy-flux scaling of \mbox{\citet{Christensen2009Nature}}, $\langle B\rangle\propto\rho^{1/6}(\sigma T_{\rm eff}^4)^{1/3}$. With one normalization $C(M)$ per 0.1~$M_\odot$ interval, fitted to the pre-ZAMS stars, the median residuals below and above 10~Myr are between $-0.08$ and $+0.09$~dex; slower rotators fall below the scaling.
    
    \item These results support a picture in which stellar structure sets the characteristic magnetic-field amplitude during the early PMS, while rotation becomes the dominant regulator only after stars have undergone substantial contraction and developed more mature internal structures.

\end{enumerate}

Together, these results provide a homogeneous empirical magnetic evolutionary sequence across the PMS and early MS. Future work should extend this framework to younger protostellar systems, lower-mass stars, and more densely sampled age intervals, while combining Stokes-$I$ measurements with spectropolarimetric constraints on large-scale topology. Incorporating these empirical trends into coupled models of stellar structure, rotation, dynamos, and high-energy emission will be essential for determining how magnetic fields shape both stellar evolution and the early atmospheric histories of planetary systems.

\begin{acknowledgments}
This work used data from the Immersion Grating Infrared Spectrometer (IGRINS), which was developed under a collaboration between the University of Texas at Austin and the Korea Astronomy and Space Science Institute (KASI) with the financial support of the US National Science Foundation under grants AST-1229522, AST-1702267 and AST-1908892, McDonald Observatory of the University of Texas at Austin, the Korean GMT Project of KASI, the Mt. Cuba Astronomical Foundation and Gemini Observatory. The RRISA is maintained by the IGRINS Team with support from McDonald Observatory of the University of Texas at Austin and the US National Science Foundation under grant AST-1908892. We are grateful to the many PIs and observers whose efforts in designing, proposing, and carrying out IGRINS programs, as well as the staff that reduced the data and made the archival RRISA resource possible. Their investment of telescope time and expertise created the dataset that enabled this study. This research made use of Lightkurve, a Python package for Kepler and TESS data analysis \citep{lightkurve2018}.

FPP wishes to thank Sean Matt, Eric Mamajek, and Luke Bouma for insightful discussions that improved the manuscript. We also appreciated manuscript suggestions by Greg Mace. We thank Greg Feiden for providing the updated magnetic evolutionary models used in this work.

\end{acknowledgments}

\clearpage
\restartappendixnumbering
\appendix
\section{Recovery of Injected Fields}\label{sec:injections}
We tested the recovery of $\langle B\rangle$ by fitting synthetic spectra with the same pipeline as the IGRINS data. The spectra were computed from the fitting grid, convolved, sampled onto the pixels of real IGRINS spectra with their masks, given a smooth per-order continuum, and noised. Field-free spectra built on the fitted parameters, pixel layouts and signal-to-noise ratios of 16 real stars (3340--4620~K, S/N~$=83$--463 per resolution element, down to near the S/N~$=75$ floor of the sample) return $\langle B\rangle=0.02$--0.13~kG, which sets the floor of our field measurements, and a 0.5~kG field returns 0.48--0.64~kG. Single fields of 2--4~kG at S/N~$=150$ with veiling ($r_H=0.15$, $r_K=0.3$) are recovered within 10\% at $v\sin i$ from 10 to 50~km~s$^{-1}$, except 2~kG at 50~km~s$^{-1}$ (0.80 of the injected value). Distributions of field strengths (0/2/4~kG, 0/2/4/6~kG, 0/4~kG and uniform over 0--4~kG; S/N~$=100$) are recovered within 0.07~kG, or 6--10\% low when the spectrum is also veiled. The test also recovers $T_{\rm eff}$, $\log g$ and $v\sin i$; because the synthetic spectra are drawn from the fitting grid, it does not include errors of the models themselves.

\section{On the Interpretation of the Veiling Parameter $r$}\label{sec:veiling}
The veiling parameters $r_{H}$ and $r_{K}$ describe the reduction of line depths by excess continuum emission, which in young stars arises from accretion and warm inner-disk dust. Such emission is strongest in the youngest, actively accreting stars and becomes negligible for most stars by $\sim$5--10~Myr \citep[e.g.,][]{Hartigan1995, GHBC1998, Muzerolle2003, Manara2013}. Our fits follow this decline: the median $r_K$ is 0.89 for young stars below 2~Myr, 0.26 at 2--5~Myr, 0.13 at 5--10~Myr, 0.09 at 10--50~Myr and 0.05 above 50~Myr, and 0.02 for the main-sequence field dwarfs. The fraction of stars with $r_K\geq0.2$ falls from 90\% below 2~Myr to 41\% at 5--10~Myr and 2\% among the field dwarfs. Values of $r_K\geq0.2$ remain, however, in 33\% of the young stars at 10--50~Myr and 18\% of those above 50~Myr, ages at which accretion-related veiling is not expected. We do not interpret these values as physical. The fitted veiling also absorbs mismatches between the models and the spectra that weaken the lines as a whole, such as errors in the continuum placement and in the line data; in our injection tests, a spectrum with $[{\rm M/H}]=-0.5$ fitted with the solar grid acquires $r_H$ of 0.03--0.22 and $r_K$ up to 0.14 (Section~\ref{sec:grid}). We keep the veiling free for every star because it improves the fits, but $r_H$ and $r_K$ should not be read as measurements of excess emission without such checks.

Veiling reduces the depths of the lines without changing their shapes, and the field is constrained mainly by the line profiles and by the relative strengths of lines with different magnetic sensitivity. In the injection tests (Appendix~\ref{sec:injections}), veiled spectra with distributions of field strengths are recovered 6--10\% low, and veiled spectra with single fields of 2--4~kG within 10\% (except 2~kG at 50~km~s$^{-1}$, 0.80 of the injected value). This agrees with the analysis of Class~I and flat-spectrum protostars by \citet{drouglazet_magnetic_2026}, who found that veiling mainly increases the uncertainties of the fields by reducing the contrast of the photospheric lines, rather than biasing them.

\section{Surface-Gravity Grid Limits and ZAMS Age Constraints}
\label{sec:logg_limits}
The grid covers $\log g=3.0$--5.5 below 4000~K and 3.0--5.0 above (Section~\ref{sec:grid}), and $\log g$ is fitted together with the other parameters in both bands, except for the field dwarfs, whose $\log g$ is constrained by the HR diagram (Section~\ref{sec:logg_hrd}). Fits whose posterior reaches the lower edge of the grid are excluded (Section~\ref{sec:sample}); no star in the analyzed sample has a posterior median within 0.05~dex of the lower edge, and no field dwarf is near the upper edge: the highest $\log g$ is 5.26 for those constrained by the HR diagram and 5.37 for the six with solar-metallicity fits. Near the ZAMS the Kiel diagram loses its sensitivity to age. We therefore do not assign the main-sequence field dwarfs a pre-main-sequence age. They are given the age of the magnetic ZAMS at their mass (from the HR diagram, or the Kiel diagram for the five without an HR-diagram gravity) as a lower limit, and they enter the age-binned analyses as the main-sequence reference in a separate panel in Figure~\ref{fig:B_ro_age}. Of the 499 young stars, 39 also lie at or below the magnetic ZAMS; they are assigned the ZAMS age at their $T_{\rm eff}$, also as a lower limit. Right-pointing arrows in the age plots mark these lower limits. Their lengths are not uncertainty intervals, and substantially older ages, of order Gyr for the field dwarfs, are not excluded. The limits depend on the adopted evolutionary models and are not calibrated one-sided confidence limits.
\section{Systematic Differences in MOOGSTOKES-Based Synthetic Grids}\label{sec:moogstokes}

MOOGSTOKES \citep{Deen2013}, the polarized extension of the LTE code MOOG \citep{Sneden12_moog_lte}, has been widely used for near-infrared Zeeman analyses of young stars and M dwarfs \citep[e.g.,][]{Flores2019, lopez2021, lopez-valdivia_igrins_2023, han_magnetic_2023, flores_ishell_2024, PerezPaolino2025separating, Myself_rotation}. Many IGRINS studies use the public grid of \citet{LopezValdiviaCode} (hereafter the LV21 grid), computed with MOOGSTOKES, MARCS atmospheres \citep{Gustafsson2008}, VALD3 atomic data \citep{Ryabchikova2015} and the line data of \citet{Flores2019}. Because many IGRINS studies use MOOGSTOKES or the LV21 grid, and our analysis uses FastSpec spectra \citep{Kochukhov2026FastSpec}, we compared the two. We used the LV21 grid as distributed, the public MOOGSTOKES code of \citet{Deen2013} as distributed on GitHub (version 1.00 of June 2013 and the current version of January 2014, both based on the February 2013 release of MOOG), and the MOOG versions released between 2013 and 2019. We found the three differences described below. The missing H$_2$O opacity concerns how the grid was computed, and the atomic-line populations and the solver concern the code versions we examined; later modified versions of the code, and grids computed with other inputs, may differ. All three grow toward lower $T_{\mathrm{eff}}$, and most are small for K-type stars. Their effect on a published measurement depends on the stellar parameters, the spectral regions and lines used, and the fitting method, and we do not attempt to re-evaluate such measurements here.

\subsection{Missing H$_2$O opacity}\label{sec:moog_h2o}

\begin{figure*}
\centering
\includegraphics[width=\linewidth]{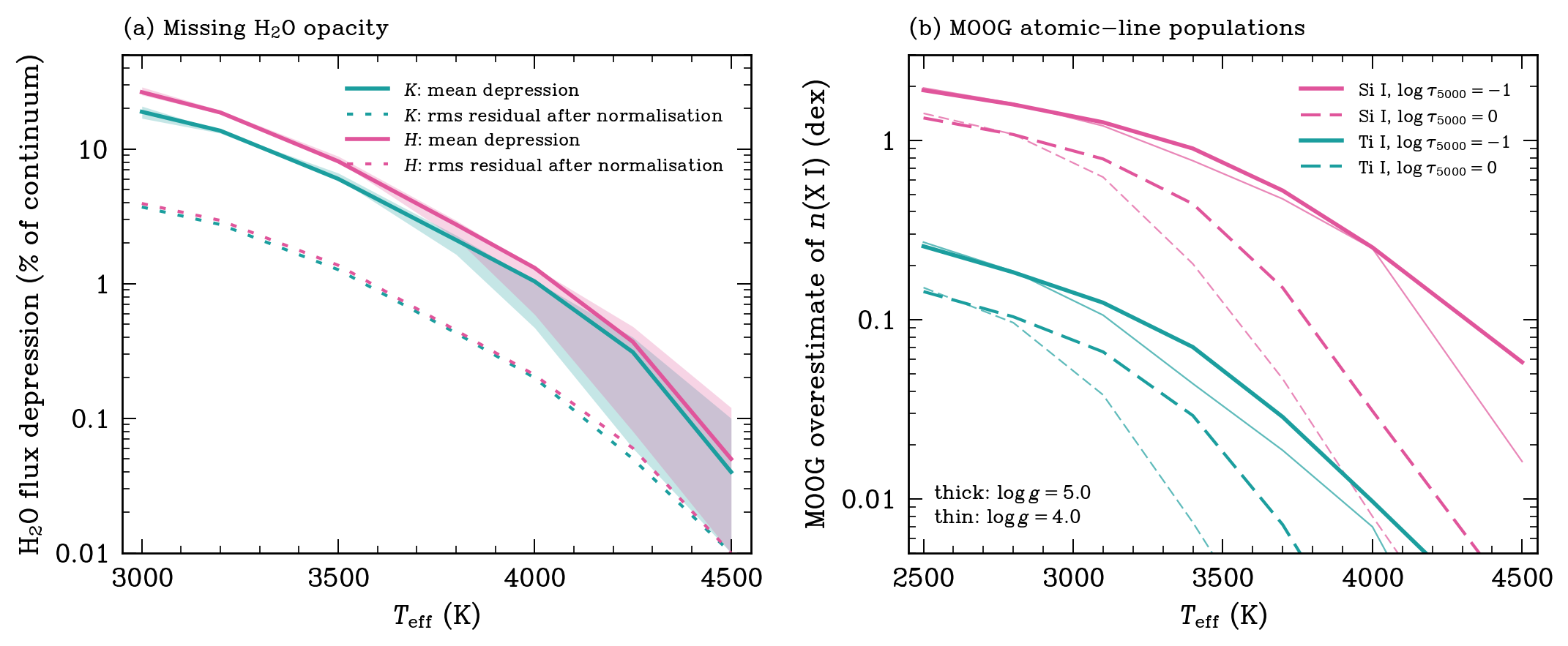}
\caption{(a) Mean depression of the flux by H$_2$O averaged over the interval 1.558--1.568~$\mu$m ($H$) and five intervals between 2.200 and 2.315~$\mu$m ($K$) at $R=45{,}000$ and $v\sin i=10$~km~s$^{-1}$, from FastSpec with the POKAZATEL line list. Solid lines: $\log g=4.5$; bands: range over $\log g=3.5$--5.0; dotted lines: rms of the residual left after pseudo-continuum normalization. (b) Overestimate of the neutral-atom number density of Si and Ti by the atomic-line populations of MOOG (Saha populations without molecular binding), at $\log\tau_{5000}=-1$ (solid) and 0 (dashed), for $\log g=5.0$ (thick) and 4.0 (thin).}\label{fig:moog_opac}
\end{figure*}

The LV21 grid contains atomic lines, CO and OH, but no H$_2$O lines. MOOGSTOKES computes line populations only for diatomic molecules, so H$_2$O lines cannot be included without modifying the code; MOOG added them in its 2019 release. Between atomic lines its flux stays at 0.996--0.998 of the continuum, whereas FastSpec spectra that include the POKAZATEL H$_2$O list \citep{Polyansky2018} fall to 0.81--0.94 at $T_{\mathrm{eff}}=3200$--3500~K. Figure~\ref{fig:moog_opac}a shows the mean depression of the flux by H$_2$O at $R=45{,}000$, averaged over one $H$-band interval (1.558--1.568~$\mu$m) and five $K$-band intervals between 2.200 and 2.315~$\mu$m that contain the main magnetic, temperature and gravity diagnostics (Na~\textsc{i}, Ti~\textsc{i}, Ca~\textsc{i} and CO). It is 17--21\% ($K$) and 25--29\% ($H$) at 3000~K, 13--14\% and 18--19\% at 3200~K, 6--7\% and 8--9\% at 3500~K, 1.6--2.9\% at 3800~K, 0.5--1.3\% at 4000~K, and $\leq0.5\%$ at $\geq4250$~K (range over $\log g=3.5$--5.0).

A pseudo-continuum normalization removes the smooth part of this absorption but not the blended H$_2$O lines. Their residual after normalization has an rms of 3.4--4.9\% at 3000~K, 2.6--3.5\% at 3200~K, 1.3--1.5\% at 3500~K, 0.3--0.5\% at 3800~K, and $\leq0.2\%$ at $\geq4000$~K (dotted lines in Figure~\ref{fig:moog_opac}a). The blends dilute the metal lines, and an H$_2$O-free model compensates with veiling and lower surface gravity. We fitted H$_2$O-bearing FastSpec spectra (S/N = 100, $v\sin i=10$~km~s$^{-1}$, $\log g=4.5$) with the LV21 grid, using pseudo-continuum normalization and the spectral intervals above, and compared the results with fits of H$_2$O-free spectra with the same noise. The H$_2$O-free fits find $K$-band veiling of $r_K=0.06$--0.08 at 3800~K, 0.11--0.14 at 3500~K and 0.18--0.23 at 3200~K, although no veiling was injected. At the same temperatures $\log g$ is underestimated by 0.03--0.05, 0.17--0.20 and 0.39--0.65~dex, and $T_{\mathrm{eff}}$ by 10--16, 70--79 and 120--162~K. Strong fields (2--3~kG) are recovered to within $+0.11$~kG, but weak fields are not: at 3200~K a 1~kG field is recovered 1.0~kG lower than in the H$_2$O-free control fit. At 3400~K and $\log g=5.0$, one or two of five noise realizations with $B\leq1$~kG converge to the 3000~K edge of the grid with $B=0$ and $r_K\approx0.4$. In fits with an H$_2$O-free grid, stars cooler than about 3800~K are affected, weak-field M dwarfs the most. Other molecules matter less. CN produces blends up to 1.8\% deep in the $K$ band and 5--7\% deep in the $H$ band of 4250--4500~K dwarfs (11.7\% at $\log g=3.5$), and HF lines in the CO region of the $K$ band reach depths of 2--3.6\%. The equivalent widths in the intervals above change by at most 1.2\% (CN) and 0.2\% (HF).

\subsection{Atomic-line populations without molecular binding}\label{sec:moog_pop}

MOOG solves the molecular equilibrium and uses it for the continuous opacity, the damping and the molecular lines. For atomic lines, however, subroutine \texttt{Nearly} first computes the number density of the lower level from the molecular equilibrium and then replaces it, unconditionally, with a Saha value in which the whole element is in atoms and ions. We found the same code in MOOGSTOKES and in every MOOG version we inspected (February 2013, February 2017 and November 2019). Atomic lines of elements that are largely bound in molecules are therefore too strong in cool atmospheres. The affected elements in the IGRINS bands are Si (bound in SiO) and Ti (TiO); Sc and Y lines are affected in the same way; ScO and YO are not in the default MOOG equilibrium, so even the equilibrium value would neglect their binding. Lines of Na, K, Mg, Ca, Fe, Cr, Mn and Ni change by $\leq0.02$~dex, and molecular lines are not affected.

Figure~\ref{fig:moog_opac}b shows the overestimate of the neutral-atom density, computed with the FastSpec equation of state for MARCS models. At $\log g=5.0$ and $\log\tau_{5000}=-1$ / 0 it is 0.90 / 0.44~dex for Si at 3400~K, 0.53 / 0.15~dex at 3700~K and 0.25 / 0.03~dex at 4000~K, and 0.12 / 0.07~dex for Ti at 3100~K, 0.07 / 0.03~dex at 3400~K and $\leq0.03$~dex at $\geq3700$~K. It is smaller at lower gravity (at $\log g=4.0$: Si 0.77 / 0.20~dex at 3400~K; Ti 0.11 / 0.04~dex at 3100~K), so field dwarfs are affected more than pre-main-sequence stars of the same temperature. If the equilibrium value were kept, MOOG would agree with FastSpec to within 0.01--0.03~dex for Si; both agree with the equilibrium constants of \citet{BarklemCollet2016} to within 0.06--0.08~dex. When we replace the FastSpec populations layer by layer with those of \texttt{Nearly}, FastSpec reproduces the equivalent widths of a MOOG-based synthesis to within 1--2\% (e.g., Si~\textsc{i} 15888~\AA: 313 vs.\ 316~m\AA; Ti~\textsc{i} 16635~\AA: 133 vs.\ 134~m\AA), which identifies the populations as the only cause of the difference.

\begin{figure*}
\centering
\includegraphics[width=\linewidth]{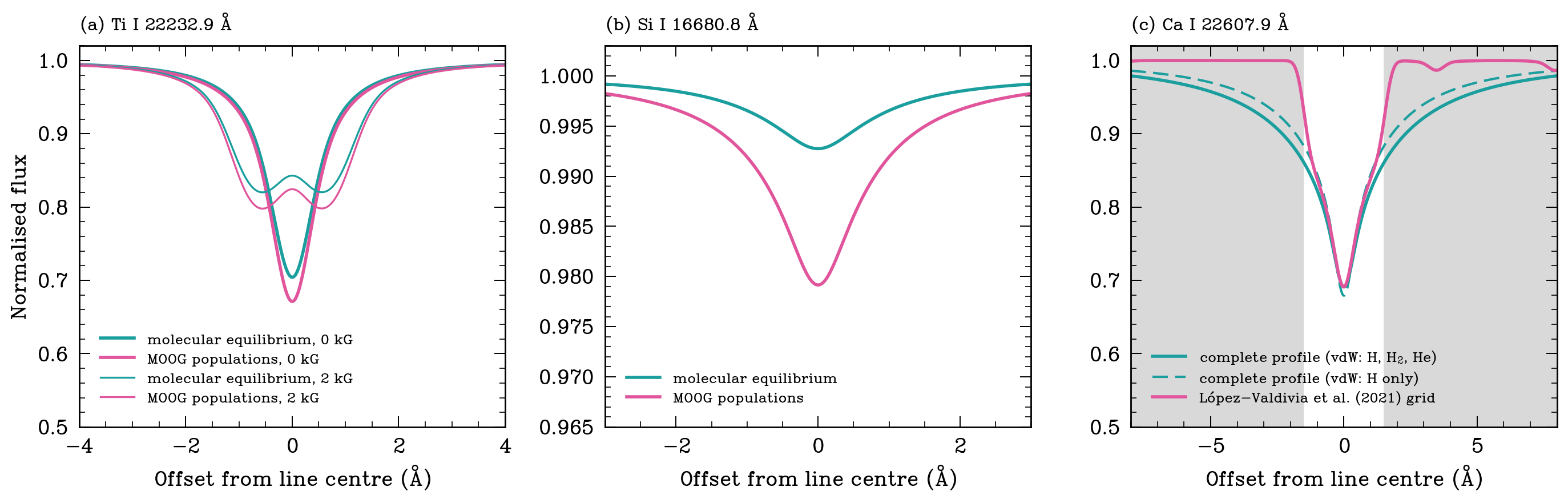}
\caption{Line profiles at $T_{\mathrm{eff}}=3300$~K and $\log g=5.0$, convolved to $R=45{,}000$. (a) Ti~\textsc{i} 22232.9~\AA\ (with its isotopic components) for $B=0$ and 2~kG, computed with FastSpec using its molecular-equilibrium populations (teal) and the atomic-line populations of MOOG (pink). (b) The same comparison for Si~\textsc{i} 16680.8~\AA\ at $B=0$. (c) Ca~\textsc{i} 22607.9~\AA\ in the grid of \citet{LopezValdiviaCode} ($B=0$, $v\sin i=2$~km~s$^{-1}$; pink) and a complete FastSpec profile of the line alone with van der Waals broadening by H, H$_2$ and He (solid) or by H only (dashed). The shaded regions are more than 1.5~\AA\ from the line center.}\label{fig:moog_lines}
\end{figure*}

Figure~\ref{fig:moog_lines}a,b shows the effect on diagnostic lines at $T_{\mathrm{eff}}=3300$~K and $\log g=5.0$. The Si~\textsc{i} lines are 2.4--2.8 times too strong in equivalent width (16680.8~\AA, 15888.4~\AA\ and 22062.7~\AA; air wavelengths). This also concerns the other Si~\textsc{i} lines used in the $H$ band (15960, 16060, 16095, 16381~\AA) and in the $K$ band (22935, 22958~\AA). The $K$-band Ti~\textsc{i} lines that carry most of the magnetic information (22211, 22233 and 22274~\AA, including their isotopic components) are 10--11\% too strong in equivalent width, and their cores are 0.03 deeper at $R=45{,}000$. For comparison, a 2~kG field increases the equivalent widths of these three lines by 12--19\% (Zeeman intensification). The ratio of the 2~kG and field-free equivalent widths itself changes by only 1--2\%. In a fit, the excess line strength must be absorbed by other parameters ($T_{\mathrm{eff}}$, $\log g$, veiling or the field). Astrophysical oscillator strengths calibrated with MOOG-based syntheses of cool stars absorb part of the excess, but only near the temperature and gravity of the calibrators, because the overestimate changes by about 1~dex for Si between 3100 and 4000~K. The same treatment enters other syntheses with these MOOG versions, so analyses of Si, Ti, Sc and Y lines in atmospheres cooler than about 4000~K could be affected as well, unless their line data were calibrated near the parameters of the stars.

\subsection{Numerical aspects of the MOOGSTOKES solver}\label{sec:moog_numerics}

The DELO solver of MOOGSTOKES divides the source function by $\mu$, although the optical depths are already slant depths. The emergent intensities are therefore multiplied by approximately $1/\mu$: at 3300~K the continuum intensity at $\mu=0.3$ is 3.0 times the disk-center value instead of the physical 0.90. The ratio $I/I_c$ at each angle is not affected, so disk integrations that normalize each angle by its own continuum are nearly unaffected. Integrations weighted by the emergent intensities over-weight the limb, by about 0.5\% in equivalent width at $B=0$ and by 4--5\% in Zeeman-intensification ratios. The solver also takes its lower boundary condition from the top layers of the atmosphere; the error is normally erased by the large optical depth, but at 2800~K it produces negative continua. With all fixes switched off, an independent rewrite of the solver reproduces the original code to $4\times10^{-7}$ in disk-integrated flux, which confirms both behaviors. How much a given grid is affected depends on its disk integration and temperature range. The numbers in this subsection were measured with version 1.00. The current GitHub version keeps the $1/\mu$ factor and the lower boundary condition, but adds a limiter on the source term of each step that reduces the limb excess at $\mu\lesssim0.5$; we have not quantified its effect on disk-integrated spectra.

\section{Tests of the Uncertainties}\label{sec:unc_tests}
This appendix describes the tests used to calibrate the realistic uncertainties of Section~\ref{sec:uncertainties}.

\textit{Repeat observations.} For 53 stars of the sample, almost all of them young, we fitted 76 additional IGRINS spectra taken up to several years apart and often with a different telescope. The epoch-to-epoch scatter is 32~K in $T_{\rm eff}$, 0.044~dex in $\log g$, 0.56~km~s$^{-1}$ in $v\sin i$, 0.12 in $r_K$ and 0.14~kG in $\langle B\rangle$. In the same order, this is 4.8, 1.8, 3.3, 6.9 and 1.9 times the posterior widths, but 0.52, 0.77, 0.56, 0.84 and 0.51 times the realistic uncertainties. The scatter also contains real changes of spots, veiling and field between epochs; refits of the same spectrum reproduce the parameters to within 6~K, 0.004~dex and 0.05~kG.

\textit{Independent analyses.} For the 24 M dwarfs in common with \citet{Reiners2022}, who analyzed CARMENES spectra with different models, our values differ from theirs by $-6$~K in $T_{\rm eff}$ (robust scatter 59~K), $-0.03$~dex in $\log g$ (0.10~dex; for these field dwarfs our $\log g$ is constrained by the HR diagram) and $+0.00$~kG in $\langle B\rangle$ (0.23~kG). For the IGRINS spectra of the 76 and 40 stars in common with \citet{lopez2021} and \citet{lopez-valdivia_igrins_2023}, fitted with a MOOGSTOKES grid (Appendix~\ref{sec:moogstokes}), the differences are $+67$ and $+60$~K (scatter 95 and 46~K), $+0.07$ and $+0.02$~dex (0.18 and 0.14~dex) and $-0.13$ and $+0.14$~kG (0.41 and 0.29~kG). The offsets in $T_{\rm eff}$ and $\langle B\rangle$ are within our realistic uncertainties; the scatter contains the errors of both analyses.

\textit{Surface gravity.} %
Section~\ref{sec:logg_hrd} compares our gravities with dynamical and HR-diagram gravities. Here the HR-diagram gravities of the sample come from SED fits: for 515 of the 884 stars with a Gaia DR3 counterpart \citep{GaiaDR3} we fitted the spectral energy distribution built from SPHEREx photometry \citep{Crill2020}, Gaia photometry and, where available, Gaia XP spectra \citep{DeAngeli2023}, and 2MASS photometry \citep{Skrutskie2006}, with BT-NextGen model atmospheres \citep{allard2014}, free extinction and a prior on the parallax. Placing $T_{\rm SED}$ and $L_{\rm SED}$ on the updated F16 tracks (Section~\ref{sec:hr}) gives a gravity $\log g_{\rm HRD}$ with a median uncertainty of 0.06~dex for the 354 stars with a usable SED fit (0.03~dex for the 177 stars defined below). For the 177 stars (69 young stars, 106 field dwarfs and two of ambiguous status) without Br$\gamma$ accretion, strong veiling ($r_K\geq0.3$), an infrared excess or Gaia RUWE $>1.4$, the median of $\log g-\log g_{\rm HRD}$ is $-0.08\pm0.02$~dex and the robust scatter is 0.17~dex (0.14~dex for the 106 field dwarfs among them, which enter this comparison with their solar-metallicity fits; Section~\ref{sec:logg_hrd}); the largest offset, $-0.15$~dex, occurs at 3300--3800~K. This comparison mostly tests the tracks: for 32 of the dynamical-mass stars, the track masses scatter by 0.10~dex about the dynamical masses. The temperature scale of the SED models and the solar metallicity of the tracks add to the offset. The dynamical gravities (Section~\ref{sec:logg_hrd}) are the more direct test, and they support the 0.05~dex floor in Table~\ref{tab:tab}, which also matches the repeatability. In the Kiel diagram, 0.05~dex in $\log g$ corresponds to about 0.08~dex in the age of a contracting PMS star.

\textit{Metallicity.} 
We tested the fits with free metallicity on 35 synthetic spectra built as in Appendix~\ref{sec:injections} (S/N~$=150$), at 3300--4500~K and $\log g=4.0$--4.5, with $[{\rm M/H}]$ from $-0.5$ to $+0.5$ on the grid layers, without a field or with a 0/2/4~kG mixture, and in part veiled. With $[{\rm M/H}]$ free, the median bias of the recovered $[{\rm M/H}]$ is at most 0.012~dex for every layer, and $\log g$, $T_{\rm eff}$ and $\langle B\rangle$ are recovered to within 0.025~dex, 5~K and 0.05~kG, whereas solar-metallicity fits of the non-solar spectra are off by 0.28--0.58~dex in $\log g$, up to 81~K in $T_{\rm eff}$ and 0.09--0.38~kG in $\langle B\rangle$ (medians per layer). Twelve spectra at $[{\rm M/H}]=-0.125$, $+0.125$ and $+0.375$, between the layers, are recovered as well as those on the layers, so the linear interpolation in $[{\rm M/H}]$ adds no bias; at 3300~K the recovered $[{\rm M/H}]$ is about 0.05~dex high both on and between the layers. Fitting $\log g$ and $[{\rm M/H}]$ together works for these synthetic spectra but not for the real cool M dwarfs, whose metallicities then drift with $\log g$ toward the lower edge of the grid and disagree with literature values; we therefore constrain $\log g$ by the HR diagram for the field dwarfs (Section~\ref{sec:logg_hrd}). The young stars are fitted at solar metallicity, which is appropriate for young associations (Section~\ref{sec:grid}).

\bibliography{spots_working.bib}{}
\bibliographystyle{aasjournalv7}

\end{document}